\documentclass[
prx,twocolumn,notitlepage,amsmath,amssymb,floats,superscriptaddress,nofootinbib,10pt]{revtex4-2}
\usepackage{orcidlink}
\usepackage{graphicx}
\usepackage{dcolumn}
\usepackage{bm}
\usepackage{tikz}
\usetikzlibrary{
    positioning,
    fit,
    backgrounds,
    arrows.meta
}
\usepackage{graphicx}
\usepackage{float}
\usepackage{hyperref}

\begin{document}
\title{Fourier-space discovery of symmetries in crystals and quasicrystals\\ with physics-informed learning}

\author{Jaros\l{}aw Paw\l{}owski \orcidlink{0000-0003-3638-3966}}
\email{jaroslaw.pawlowski@pwr.edu.pl}
\author{Jakub Kamiński}
\author{Piotr Sur\'owka \orcidlink{0000-0003-2204-9422}}
\email{piotr.surowka@pwr.edu.pl}
\affiliation{
 Institute of Theoretical Physics, Wroclaw University of Science and Technology,
Wybrzeże Wyspiańskiego 27, 50-370 Wroclaw, Poland
}

\begin{abstract}
We introduce a physics-informed learning framework for discovering symmetry relations directly from complex Fourier spectra, without symmetry labels or prescribed symmetry angles. Symmetry is detected at the level of individual operations and without locating a symmetry center: the Fourier-phase witnesses are invariant under a change of origin (gauge), which carries over naturally to quasicrystals, where such a center need not exist in real space. For periodic crystals, we construct a witness based on Fourier-phase linearity and, using two-dimensional wallpaper structures, demonstrate the detection of rotations and reflections, including operations absent from the training dataset, such as those of the $p4$ and $p4m$ groups. A more general witness based on phase-function additivity enables zero-shot generalization to tenfold $C_{10}$ and twelvefold $C_{12}$ rotational symmetries in quasiperiodic structures. Because the learned score is a continuous, differentiable measure of the degree of symmetry rather than a class label, it responds continuously to weak symmetry breaking, as we show for controlled $C_2$ anisotropy and for weakly broken mirrors. Finally, we show that the approach transfers without retraining to experimental electron
micrographs of crystals and of a dodecagonal quasicrystal.
\end{abstract}

\maketitle

\section{Introduction}
\label{sec:introduction}

Designing materials with prescribed properties is a central goal of modern materials science. This is particularly relevant for architected materials and metamaterials, whose physical responses can be tailored through geometry and topology \cite{Bertoldi2017,Deng2022,Ha2023,Bonfanti2024}. Machine learning (ML) has accelerated structure--property prediction and enabled inverse and generative design across increasingly complex architectures \cite{XieGrossman2018,Mao2020,Lew2023,vanMastrigt2022,Zheng2023,NeuralOperators2025}. However, the inverse design problem is inherently nonunique, as distinct structures may exhibit similar physical properties. Symmetry provides a natural way to organize the design space, constraining material-response tensors, spectral properties, and collective excitations. Automated symmetry identification may therefore contribute to interpretable materials characterization and symmetry-aware design \cite{Ziletti2018,Zhao2023}.

Recent advances in ML have enabled the recognition of crystallographic symmetries from diffraction patterns and structural representations \cite{Ziletti2018,Chen2023,Peng2026,ElectronGraph2026,Baggett2026}. While these approaches primarily predict crystal-system or space-group labels, a complementary direction seeks to discover the underlying symmetry transformations themselves. Recent methods have addressed discrete symmetry groups \cite{CalvoBarles2024,Karjol2024}, symmetries in learned representations \cite{Yang2024}, and continuous transformations through differentiable validity criteria \cite{Ko2024,Otto2025,Hu2025,Chen2026}. 

Despite this progress, existing approaches remain largely tied to periodic order. Label-based classifiers are trained on space or wallpaper groups, whose very definition presupposes translational periodicity, while transformation-discovery methods typically verify a candidate operation by comparing a structure with its transformed copy in real space or in a learned representation. Neither strategy carries over directly to quasicrystals, whose fivefold, eightfold, tenfold, or twelvefold rotational symmetries are incompatible with any lattice and whose point-group operations need not be realizable as exact real-space symmetries about any single point. ML studies of quasicrystals have instead focused on identifying quasicrystalline phases from chemical composition~\cite{Liu2021QC,Liu2023QC} or diffraction data~\cite{Uryu2024QC}, rather than on resolving the symmetry operations themselves. To our knowledge, no learning framework currently discovers individual symmetry operations in periodic and quasiperiodic structures on the same footing. This is precisely the gap we aim to fill, and it raises the question: can crystallographic symmetry operations be learned directly from structural data, without prescribed angles or group labels, in a way that applies equally to crystals and quasicrystals?

Our central result is that this question can be answered affirmatively by recasting symmetry discovery in the language of Fourier-space crystallography. This step is less direct than it may appear: the natural real-space strategy of comparing a structure with its transformed copy requires knowledge of the symmetry center and breaks down for quasicrystals, whereas in Fourier space symmetry is encoded in phase relations between Bragg amplitudes that can be evaluated without locating any center and that apply equally to periodic and quasiperiodic order. In the formulation developed by Mermin and collaborators, these relations take the form of phase functions on the Fourier module that encode the choice of spatial origin~\cite{Mermin1992,KonigMermin1999,Lifshitz1996}. For periodic structures, point symmetries produce phase differences that depend linearly on reciprocal-space coordinates, whereas for quasiperiodic structures only the more general property of phase additivity survives. These two signatures form the basis of the symmetry witnesses developed in this work.

Here, we exploit this property to develop a physics-informed neural framework for discovering crystallographic point symmetries. Sharing the broader objective of transformation discovery with Calvo-Barlés~\emph{et al.}~\cite{CalvoBarles2024} and the use of differentiable verification criteria with Ko \emph{et al.}~\cite{Ko2024}, our approach introduces a symmetry score derived specifically from Fourier-space phase relations. A neural network (NN) proposes candidate rotations and reflections, while a structure-tensor measure evaluates the directional coherence of the resulting phase-derived patterns and supplies the training signal without symmetry labels or target angles. We demonstrate operation-level symmetry discovery across selected wallpaper groups, including generalization to previously unseen fourfold-symmetric structures, and discuss potential extensions to quasiperiodic materials. 
Finally, we test the method on experimental electron micrographs of
crystals and a dodecagonal quasicrystal, without retraining.

\section{Crystallography in Fourier space}
\label{sec:fourier_crystallography}

The discovery of quasicrystals motivated a formulation of crystallography in which long-range order is characterized by discrete Fourier components rather than by periodicity in real space. Building on the reciprocal-space approach of Bienenstock and Ewald~\cite{BienenstockEwald1962}, Rokhsar, Wright, and Mermin~\cite{rokhsar1988}, and its subsequent development by Mermin~\cite{Mermin1992} (see also Lifshitz~\cite{Lifshitz1996}), this framework treats periodic and quasiperiodic crystals on essentially the same footing. Its central observation is that crystallographic symmetry need not map a density onto an identical density at a fixed origin: it is sufficient that the transformed and original structures be statistically indistinguishable.
For a density $\rho(\mathbf r)$, indistinguishability of $\rho$ and $\rho'$ means equality of their positionally averaged $n$-point correlations for every $n$, in a limit $V\to\infty$,
\begin{equation}
\frac{1}{V}\int_V d^d r\,
\prod_{a=1}^{n}\rho(\mathbf r_a-\mathbf r)
=
\frac{1}{V}\int_V d^d r\,
\prod_{a=1}^{n}\rho'(\mathbf r_a-\mathbf r).
\label{eq:indistinguishability}
\end{equation}
This criterion is particularly useful for aperiodic crystals, for which a point-group operation need not be realizable as an exact real-space symmetry about any single point. In Fourier space, however, indistinguishability admits a compact description in terms of \emph{phase} relations between Bragg amplitudes~\cite{Mermin1992,Lifshitz1996}.

\subsection{Fourier modules and phase functions}
\label{subsec:phase_functions}

We use the convention
\begin{equation}
\rho(\mathbf r)=\sum_{\mathbf k\in L}\rho(\mathbf k)
 e^{2\pi i\mathbf k\cdot\mathbf r},
\label{eq:fourier_expansion}
\end{equation}
where $L$ is the Fourier module generated by integer combinations of the Bragg wave vectors. For a periodic crystal in $d$ dimensions, $L$ has rank $d$ and is the usual reciprocal lattice. A quasiperiodic crystal may instead have rank $D>d$, while retaining a discrete diffraction spectrum. Thus the Fourier-module formulation extends naturally to quasicrystals without requiring a periodic real-space unit cell~\cite{Lifshitz1996}.

If $g$ is an orthogonal point-group operation preserving $L$, the corresponding Fourier coefficients satisfy
\begin{equation}
\rho(g\mathbf k)=e^{2\pi i\Phi_g(\mathbf k)}\rho(\mathbf k),
\qquad \mathbf k\in L,
\label{eq:phase_function}
\end{equation}
where $\Phi_g:L\to\mathbb R/\mathbb Z$ is a phase function. It is additive modulo integers on $L$~\cite{Lifshitz1996}, 
\begin{equation}
\Phi_g(\mathbf{k}_1+\mathbf{k}_2)
\equiv\Phi_g(\mathbf{k}_1)+\Phi_g(\mathbf{k}_2)
\quad(\mathrm{mod}\ 1),
\label{eq:additivity}
\end{equation}
and the composition of point-group operations imposes the compatibility relation
\begin{equation}
\Phi_{gh}(\mathbf k)\equiv
\Phi_g(h\mathbf k)+\Phi_h(\mathbf k)\pmod 1.
\label{eq:phase_compatibility}
\end{equation}
These relations encode information that is absent from diffraction intensities alone. In particular, Fourier-space crystallography describes nonsymmorphic operations (e.g. glide reflections) and systematic extinctions through gauge-invariant phase information~\cite{KonigMermin1999}.

A change of real-space origin or, more generally, a change between indistinguishable densities corresponds to
\begin{equation}
\rho'(\mathbf k)=e^{2\pi i\chi(\mathbf k)}\rho(\mathbf k),
\label{eq:gauge_density}
\end{equation}
with an additive gauge function $\chi$ on $L$. Consequently,
\begin{equation}
\Phi'_g(\mathbf k)\equiv
\Phi_g(\mathbf k)-\chi(\mathbf k-g\mathbf k)\pmod 1.
\label{eq:gauge_phase}
\end{equation}
Crystallographic symmetry is therefore associated with gauge-equivalence classes of phase functions, rather than with a particular choice of spatial origin~\cite{Mermin1992,Lifshitz1996}. For periodic structures, the gauge function can be represented by a real-space translation, $\chi(\mathbf k)=-\mathbf k\cdot\mathbf u$ under our Fourier convention. For quasiperiodic structures, an additive function on a rank-$D$ module need not be expressible using a single $d$-dimensional translation vector. This distinction is important: additivity on the Fourier module is more general than a linear phase ramp in the physical wave-vector coordinates.

\subsection{Affine transformations and the origin of linear phase ramps}
\label{subsec:affine_fourier}

The connection between real-space geometry and reciprocal-space phase is made explicit by the affine Fourier theorem~\cite{McGuyer2023}. For an invertible matrix $A$ and translation $\mathbf t$, define the actively transformed density
\begin{equation}
\rho'(\mathbf r)=\rho\!\left(A^{-1}(\mathbf r-\mathbf t)\right).
\label{eq:affine_density}
\end{equation}
Its Fourier transform obeys
\begin{equation}
\rho'(\mathbf k)=|\det A|\,
 e^{-2\pi i\mathbf k\cdot\mathbf t}\,
 \rho(A^{\mathsf T}\mathbf k).
\label{eq:affine_fourier}
\end{equation}
Thus the linear part of the affine map acts on reciprocal vectors through the transpose, whereas translation produces a phase factor linear in $\mathbf k$. For rotations and reflections, $A=g\in O(2)$ and $|\det g|=1$; no amplitude rescaling occurs.

In particular, a point symmetry about $\mathbf r_0$ acts in real space as
$\mathbf r\mapsto g(\mathbf r-\mathbf r_0)+\mathbf r_0$.
If the density is invariant under this operation, Eq.~\eqref{eq:affine_fourier} ($\mathbf{t}=(I-g)\mathbf{r}_0$) gives
\begin{equation}
\frac{\rho(g\mathbf k)}{\rho(\mathbf k)}
=\exp\!\left[2\pi i\,(\mathbf k-g\mathbf k)\cdot\mathbf r_0\right],
\label{eq:phase_ramp_origin}
\end{equation}
where the ratio is understood only where $\rho(\mathbf k)\ne0$. The phase is therefore
\begin{equation}
\Phi_g(\mathbf k)\equiv
\mathbf k\cdot(I-g^{\mathsf T})\mathbf r_0\pmod 1.
\label{eq:linear_phase_ramp}
\end{equation}
For a fixed operation $g$, this is a linear function of the two reciprocal-space coordinates. Its constant-phase contours form parallel lines. This geometric signature motivates our phase-linearity witness: rather than explicitly locating the symmetry center $\mathbf r_0$, we search for transformations whose Fourier ratios exhibit globally aligned phase ramps.

For periodic structures ($D=d$), the additivity of the phase function implies its linearity in physical reciprocal space (mod 1). Eq.~\eqref{eq:phase_ramp_origin} provides an explicit geometric realization of this property for a point symmetry $g$ about $\mathbf{r}_0$.
For quasiperiodic structures, however, additivity does not generally imply linearity in physical reciprocal space. A more general witness based directly on phase additivity is introduced in Sec.~\ref{sec:additivity}.

\subsection{Wallpaper groups as a benchmark}
\label{subsec:wallpaper_groups}

Two-dimensional periodic patterns admit exactly 17 wallpaper groups. They combine translations with rotations, reflections, and, in nonsymmorphic cases, glide reflections. Their allowed rotational orders are $1$, $2$, $3$, $4$, and $6$, as required by the crystallographic restriction. Table~\ref{tab:wallpaper_families} summarizes the groups by their rotational order; within each family, the presence and placement of mirrors and glides distinguish different space-group structures.

\begin{table}[t]
\caption{The 17 wallpaper groups organized by the highest rotational order.
Groups included in the training dataset are highlighted in bold.
}
\label{tab:wallpaper_families}
\begin{ruledtabular}
\begin{tabular}{ccl}
Highest rotation & Number & Wallpaper groups \\
\hline
$1$ & 4 & $p1,\;pm,\;pg,\;cm$ \\
$2$ & 5 & $\bm{p2},\;pmm,\;pmg,\;pgg,\;cmm$ \\
$3$ & 3 & $\bm{p3},\;\bm{p3m1},\;\bm{p31m}$ \\
$4$ & 3 & $p4,\;p4m,\;p4g$ \\
$6$ & 2 & $\bm{p6},\;\bm{p6m}$ \\
\end{tabular}
\end{ruledtabular}
\end{table}

Wallpaper groups offer a controlled but nontrivial test of symmetry discovery. Their low dimensionality makes it possible to visualize candidate operations and the corresponding Fourier-phase patterns, while their diversity probes rotational order, mirror orientation, and the distinction between point-group and full space-group information. For example, $p3m1$ and $p31m$ share the same abstract point group but differ in the arrangement of mirror lines relative to the lattice. This makes the 17 groups a useful setting in which to test whether a model learns geometrical operations rather than merely reproducing class labels. Our present method primarily proposes and verifies point operations; identifying a full wallpaper group, including glide and translational information, is a more demanding task and should be assessed separately.

\section{Physics-informed symmetry discovery}\label{sec:model}
\subsection{Reciprocal-space symmetry witness}
Our approach separates symmetry proposal $g$ from physical verification: a NN learns to score candidate point operations, while a phase function-based criterion determines whether they are compatible with the input structure. This avoids naive learning a direct mapping from Fourier maps to a fixed set of crystallographic labels. For a point symmetry $g$ about an unknown center $\mathbf r_0$, according to Eqs.~\ref{eq:phase_ramp_origin} and~\ref{eq:linear_phase_ramp},
the resulting phase function $\Phi_g(\mathbf k)=\mathbf{k}\cdot\mathbf{r}_g$, $\mathbf r_g=(I-g^\top)\mathbf{r}_0$ is linear in $\mathbf k$, even when the symmetry center is not known. This motivates searching for the characteristic phase pattern rather than locating the center explicitly. For a proposed transformation $g$, we compute the numerically regularized ratio and phase-derived map
\begin{equation}
R_g(\mathbf k)=\frac{\rho(g\mathbf k)}{\rho(\mathbf k)+\epsilon},\quad
P_g= G_K\!\left[\operatorname{Im} R_g\right],
\label{eq:ratio}
\end{equation}
with $\epsilon=10^{-8}$.
Here $G_K$ denotes fixed $5\times5$ Gaussian convolutions (four before and three after a stride-two convolution), followed by a central crop used for smoothing the phase function with Gaussian kernel $K$ -- see Appendix~\ref{app:gaussian_filtering} for more details. Linear phase ramps yield approximately parallel striped structure in $P_g\simeq\sin(\mathbf{k}\cdot\mathbf{r}_g)$ which has to be detected. This is our numerical \emph{symmetry witness}, serving as robust invariance criterion for finite, windowed data.

\begin{figure}[btp]
    \centering
    \includegraphics[width=0.49\textwidth]{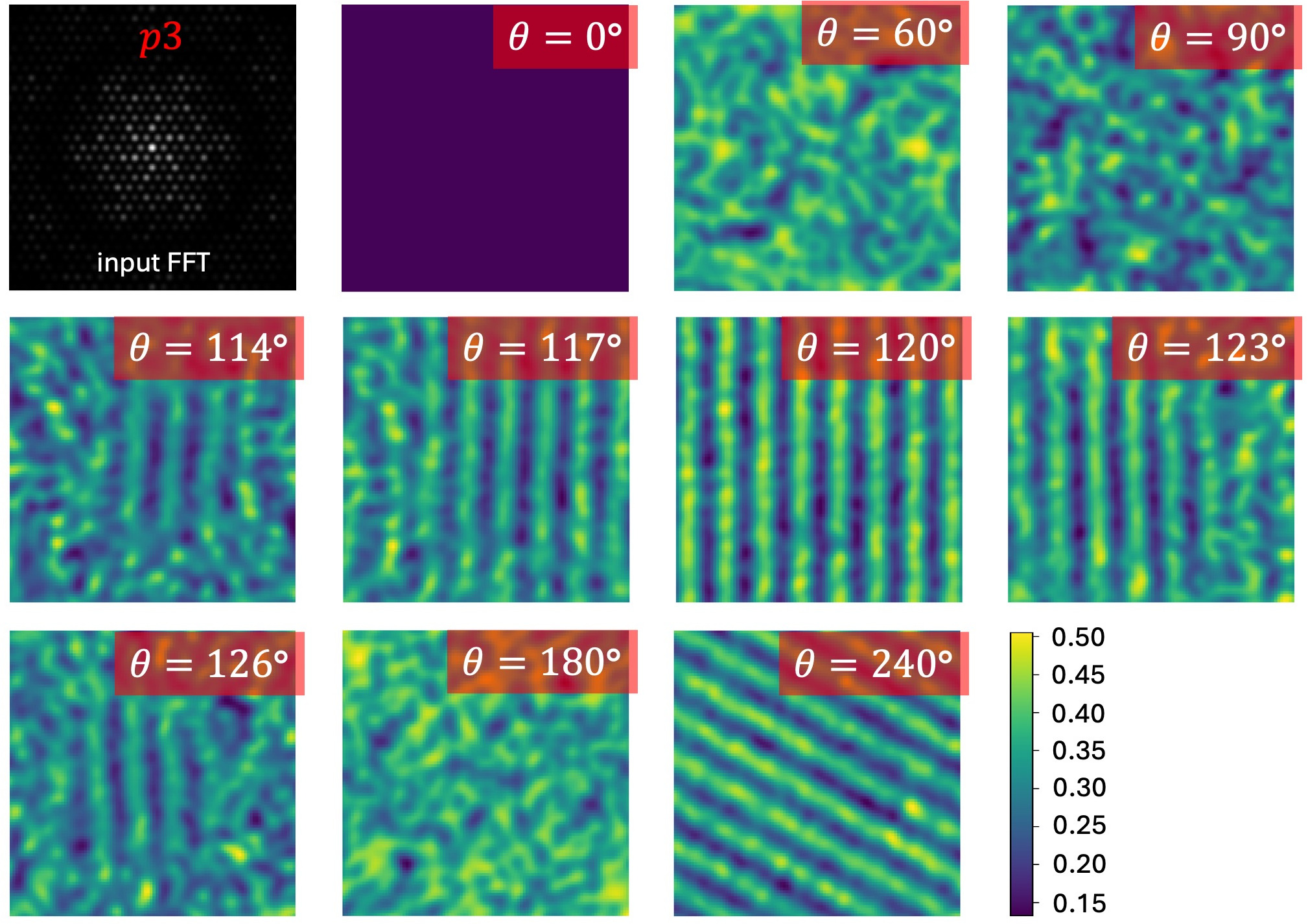}
    \caption{Emergence of phase ramps on symmetry witness map $P_\alpha$ when getting closer with $\alpha$ to the present symmetry. Showed on the $p3$ group with the main symmetry being rotations by $120^{\circ}$ and $240^{\circ}$.}
    \label{fig:phase_maps}
\end{figure}

As an illustrative example, Fig.~\ref{fig:phase_maps} shows the gradual emergence of coherent stripe patterns in the symmetry witness $P_g$ as the rotation angle approaches the actual symmetry angles of a $p3$ structure.
The emergence of directional coherence ramps provides a characteristic signature of the underlying symmetry and motivates the quantitative criterion introduced in Sec.~\ref{sec:symmetry_detectors}.

\subsection{Structure tensor-based score}
\label{sec:symmetry_detectors}

\begin{figure*}[htbp]
    \centering
    \includegraphics[width=\textwidth]{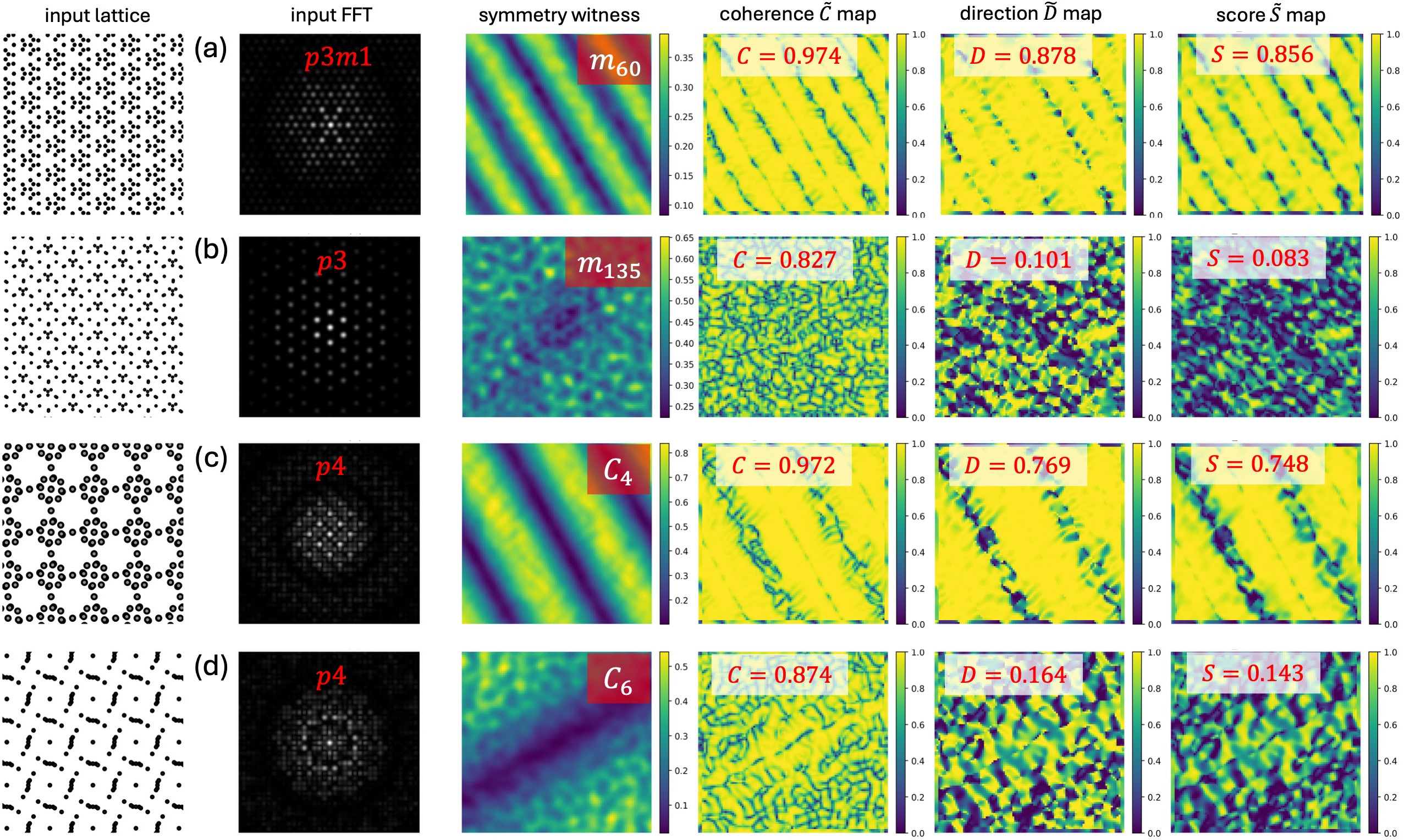}
    \caption{
    Examples of the symmetry witness $P_g$ and the corresponding structure tensor maps $\tilde{C}$, $\tilde{D}$, and $\tilde{S}$ for symmetry operations present [(a), (c)] and absent [(b), (d)] in the input structures. The corresponding global metrics $C$, $D$, and $S$ are indicated in each row.
    }
    \label{fig:maps}
\end{figure*}

During the training each symmetry candidate is evaluated by
the same parameter-free physical verification module.
For each transformation $g_j$, differentiable bilinear
sampling evaluates $\rho(g_j\mathbf{k})$, from which the
phase-derived symmetry witness $P_j$ is constructed using
Eq.~\eqref{eq:ratio}.
Spatial gradients of the witness $\mathbf q_j=\nabla P_j$, computed using
Sobel operators, define the local $2\times2$ \emph{structure tensor}, a tool widely used in computer vision~\cite{Bigun1987,Kass1987} and materials science~\cite{Krause2010,Jeppesen2021},
\begin{equation}
J_j(\mathbf{k})=
\left\langle
\mathbf q_j\mathbf q_j^{\mathsf T}
\right\rangle_{3\times3},
\qquad
J_j=
\begin{pmatrix}
J_{xx} & J_{xy}\\
J_{xy} & J_{yy}
\end{pmatrix},
\label{eq:structure_tensor}
\end{equation}
where $\langle\cdot\rangle_{3\times3}$ denotes spatial
averaging over a $3\times3$ neighborhood.
The local gradient energy, coherence, and orientation
are then given by
\begin{equation}
\begin{aligned}
E(\mathbf k) &= J_{xx}+J_{yy},\\
\tilde{C}(\mathbf k) &= \frac{
\sqrt{(J_{xx}-J_{yy})^2+4J_{xy}^2+\epsilon}
}{E+\epsilon},\\
2\beta(\mathbf k) &= \operatorname{atan2}
(2J_{xy},J_{xx}-J_{yy}).
\end{aligned}
\label{eq:tensor}
\end{equation}

To suppress contributions from low-contrast regions,
we introduce the binary validity mask
$V(\mathbf{k})=\mathbf{1}[E(\mathbf{k})>
0.25\langle E\rangle]$
and weights $w(\mathbf k)=E\tilde{C}V$.
The weighted mean coherence, global directional
consistency, and phase-linearity score are defined as
\begin{equation}
\begin{aligned}
C_j&=\langle\tilde{C}\rangle_w=
\frac{1}{W}\sum_{\mathbf{k}}w(\mathbf{k})\tilde{C}(\mathbf{k}),\\
D_j&=\langle e^{i2\beta}\rangle_w=
\frac{1}W{} \left|\sum_{\mathbf{k}}w(\mathbf{k})e^{2i\beta(\mathbf{k})}\right|
,\\
S_j &= C_j D_j,
\end{aligned}
\label{eq:score}
\end{equation}
with $W=\sum_{\mathbf{k}}w+\epsilon$.
We also introduce direction map $\tilde{D}(\mathbf k)=\frac{1}{2}\left(\cos({2\beta(\mathbf k)})+1\right)$, as well as score $\tilde{S}(\mathbf k)=\tilde{C}(\mathbf{k})\tilde{D}(\mathbf{k})$ map.
While $C_j$ measures the local coherence of
linear features, $D_j$ quantifies their global alignment.
Their product thus provides a proxy for the linearity
of the Fourier phase function without explicitly
unwrapping or fitting its phase.

Fig.~\ref{fig:maps} illustrates how the structure tensor-based metrics distinguish actual symmetry operations from arbitrary transformations. For the $m_{60}$ reflection of a $p3m1$ structure and the $C_4$ rotation of a $p4$ structure [Figs.~\ref{fig:maps}(a) and ~\ref{fig:maps}(c)], the symmetry witness exhibits coherent parallel stripes, resulting in high values of both $C$ and $D$. In contrast, for transformations that are not symmetries of the input structure: $m_{135}$ mirror for $p3$ and $C_6$ for $p4$ [Figs.~\ref{fig:maps}(b) and \ref{fig:maps}(d)], locally coherent features may still be present, but their orientations vary across the map. Consequently, $C$ may remain relatively high, while the low directional consistency $D$ substantially reduces the overall symmetry score $S$. This illustrates the importance of combining both metrics rather than relying on local coherence alone.

The angular dependence of the structure tensor-based scores is further examined in Appendix~\ref{app:appstructure_tensor}, while additional examples of the symmetry witness and the corresponding structure tensor maps are presented in Appendix~\ref{app:addmaps}.

\subsection{Convolutional encoder and symmetry-score heads}

\begin{figure*}[t]
\centering
\includegraphics[width=\textwidth]{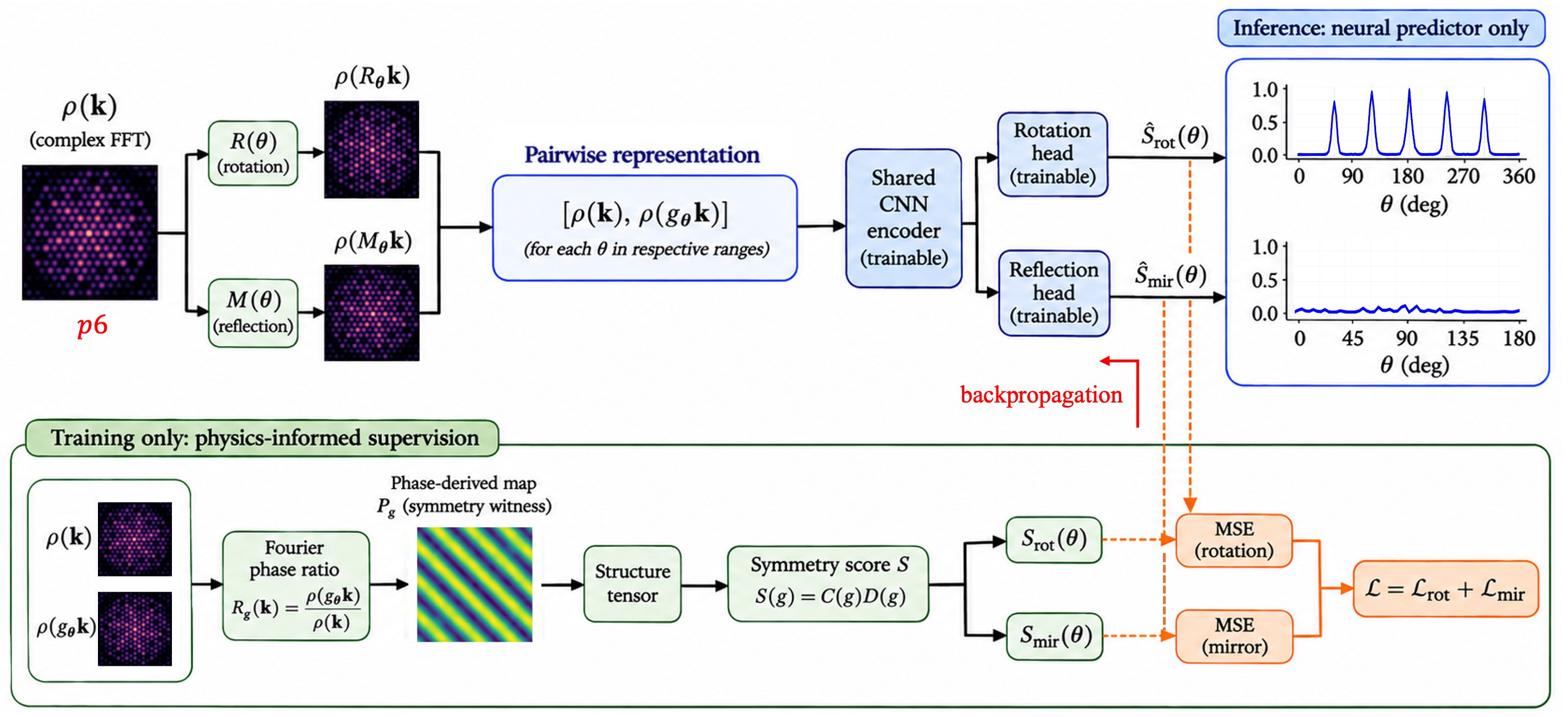}
\caption{Overview of the physics-informed symmetry discovery framework. The neural branch (blue) processes the original and transformed Fourier representations using a shared convolutional encoder and two prediction heads for rotations and reflections. The physics-based branch (green) provides the training targets derived from the Fourier-space symmetry witness.}
\label{fig:architecture}
\end{figure*}

We now turn to the neural symmetry detector. During our initial experiments with the network architecture and training procedure, we found that learning to evaluate candidate symmetry operations over a continuous range of transformation parameters was more effective than directly predicting a discrete set of symmetry operations and subsequently verifying them using a physics-based criterion. Therefore, in our approach, we train a NN to approximate the symmetry score as a function of a prescribed transformation.
The overall architecture and training procedure are illustrated in Fig.~\ref{fig:architecture}.
The framework consists of two branches: a trainable neural predictor (blue boxes) and a fixed physics-based module (green) that provides the $S$ targets during training. During inference, only the neural predictor is evaluated.

In the following, we restrict our considerations to rotations and reflections. For a complex Fourier map \(\rho(\mathbf{k})\) and an orthogonal transformation \(g_\theta\), we construct the pairwise representation
\begin{equation}
X_{g_\theta}=
\left[\rho(\mathbf{k}),\,\rho(g_\theta\mathbf{k})\right],
\end{equation}
where the transformed Fourier map is obtained by spatial interpolation. The transformation \(g_\theta\) represents either a rotation \(R_\theta\), with \(\theta\in[0,2\pi)\), or a reflection \(M_\theta\), with \(\theta\in[0,\pi)\).
By providing both the original and transformed Fourier maps, we allow the network to learn the relations between their complex Fourier coefficients rather than relying on the features of the original map alone.
The NN input has
dimensions $4\times H\times W$ (two channels representing real and imaginary part per map). 

The pairwise input is processed by a shared convolutional encoder, followed by two trainable regression heads for rotations and reflections. Each head produces a single scalar prediction, as presented in Fig.~\ref{fig:architecture},
\begin{equation}
\hat S_{\mathrm{rot}}(\theta)
=f_{\mathrm{rot}}(X_{R_\theta}),\qquad
\hat S_{\mathrm{mir}}(\theta)
=f_{\mathrm{mir}}(X_{M_\theta}).
\end{equation}
The two heads share the same feature representation but are trained to approximate the symmetry scores associated with their respective transformation families.

The shared CNN encoder consists of three convolutional stages with 32, 64, and 128 channels, respectively, each comprising a stride-two convolution followed by a residual block with group normalization and SiLU activation, and subsequently an adaptive average pooling layer ($4\times4$) and a fully connected layer producing a 256-dimensional latent representation. Two independent output heads, each consisting of a linear layer followed by a sigmoid activation, map this representation onto scalar symmetry scores for candidate rotations and reflections, respectively.

\subsection{Physics-informed training}

The structure tensor-based verification module introduced in Sec.~\ref{sec:symmetry_detectors} provides the training targets for the neural predictor. For each input Fourier map and sampled transformation \(g_\theta\), the symmetry witness \(P_{g_\theta}\) is constructed from the Fourier ratio using Eq.~\eqref{eq:ratio}. Its directional structure is quantified by the coherence \(C(g_\theta)\) and consistency \(D(g_\theta)\), yielding the symmetry score
\[
S(g_\theta)=C(g_\theta)D(g_\theta).
\]
These scores are computed using a fixed, physics-based procedure and serve as regression targets. The NN is trained to reproduce them using the pairwise Fourier representation.

For a batch of Fourier maps and sampled transformation angles, the training objective is the sum of the mean-squared errors for rotations and reflections,
\begin{equation}
\mathcal L=\mathcal L_{\mathrm{rot}}+
\mathcal L_{\mathrm{mir}},
\end{equation}
with
\[
\mathcal L_a=
\frac{1}{N_a}\sum_{i=1}^{N_a}
\left[
\hat S_a^{(i)}(\theta_i)
-
S_a^{(i)}(\theta_i)
\right]^2,
\qquad
a\in\{\mathrm{rot},\mathrm{mir}\}.
\]
The angular samples $\theta_i$ are drawn uniformly from the respective transformation ranges, with $N_a=12$ for both rotations and reflections, allowing the network to learn the continuous symmetry-score landscape rather than only the locations of its maxima.
No symmetry labels or prescribed target symmetry angles are required: loss is supplied entirely by the Fourier-space symmetry witness and the resulting structure tensor-based score.

During inference, the physical verification module is no longer evaluated. Instead, the trained network directly predicts \(\hat S_{\mathrm{rot}}(\theta)\) and \(\hat S_{\mathrm{mir}}(\theta)\) for a scan of transformation angles.
Symmetry detection can then be performed by identifying local maxima of the predicted score profiles and retaining those exceeding a prescribed acceptance threshold \(S_{\mathrm{th}}\):
\begin{equation}
\mathcal{G}_a^{\mathrm{det}}=
\left\{
g_\theta^{(a)}:
\theta\in\operatorname{LocalMax}(\hat S_a),
\quad
\hat S_a(\theta)\geq S_{\mathrm{th}}
\right\},
\label{eq:detection}
\end{equation}
with $a\in\{\mathrm{rot},\mathrm{mir}\}
$. 
The angular positions $\theta$ of the accepted peaks determine the detected symmetry operations $\mathcal{G}^\mathrm{det}=\{g^\mathrm{rot,mir}_\theta\}$.
Since the network evaluates individual transformations rather than assigning the input structure to a predefined symmetry class, this approach enables generalization -- does not restrict the detected symmetry operations to those represented in the training dataset.

\subsection{Wallpaper dataset}

The dataset comprised synthetic two-dimensional crystal lattices generated using the pyXtal library~\cite{pyxtal}. 
Each structure was generated using a $15\times15$ supercell. The training and validation datasets were restricted to six wallpaper groups: $p2$, $p3$, $p3m1$, $p31m$, $p6$, and $p6m$. The training dataset contained 2400 independently generated structures (400 per group), while the test dataset contained 480 structures (80 per group). To evaluate out-of-distribution generalization, the test dataset additionally incorporated two wallpaper groups absent from training, namely $p4$ and $p4m$, comprising a total of 640 structures.

Before computing the Fourier transform, each real-space field of $1000\times 1000$ pixels was multiplied by a 2D Gaussian window with $\sigma=120$~px to suppress boundary-induced spectral artifacts. The complex Fourier representation was then obtained using a two-dimensional FFT, with the zero-frequency component shifted to the center, and cropped to the central $300\times300$~px region.

\section{Wallpaper symmetries detection}

\begin{figure*}[t]
    \centering
    \includegraphics[width=\textwidth]{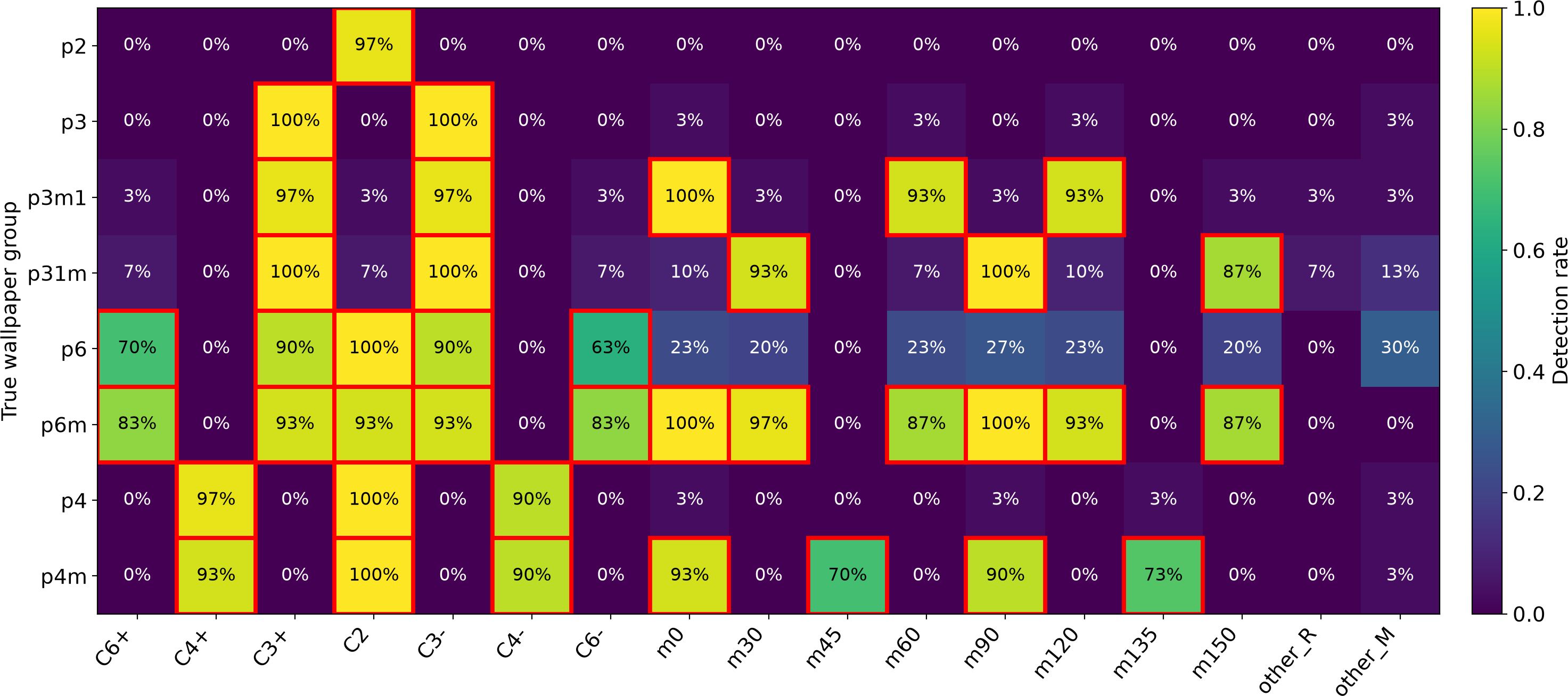}
    \caption{Detection rates of individual symmetry operations across the eight wallpaper groups included in the test dataset. Red borders indicate the symmetry operations expected for each group. The $p4$ and $p4m$ groups were not included in training. The last two columns indicate the occurrence of additional rotations and reflections not expected for the corresponding group.}
    \label{fig:det_conf}
\end{figure*}

The performance of the proposed symmetry detector is summarized in Fig.~\ref{fig:det_conf} for the eight wallpaper groups included in the test dataset. For each structure, the predicted rotation and reflection score profiles $\hat{S}$ were evaluated, and symmetry operations were extracted using the peak detection criterion, Eq.~\eqref{eq:detection}, with assumed $S_\mathrm{th}=0.6$. The detected operations were matched to a set of reference rotations $C_n$ and reflections $m_\mathrm{deg}$ with an angular tolerance of $\pm5^\circ$. Each cell in Fig.~\ref{fig:det_conf} represents the fraction of samples from a given wallpaper group for which the corresponding symmetry operation was detected. The red borders indicate the symmetry operations expected for each group. Additionally, the last two columns account for detected rotations and reflections that do not match any of the expected symmetry operations of the corresponding group.
Although positive $C^+_n$ and negative $C^-_n$ rotations are equivalent
in terms of symmetry-group membership, they are evaluated
independently to assess the consistency of the learned
symmetry predictions.

The results show that the model successfully identifies most of the expected symmetry operations across the investigated wallpaper groups. Particularly high detection rates are obtained for twofold $C_2$ and threefold $C_3$ rotations, reaching 90--100\% for the corresponding groups. The model also distinguishes between the $p3m1$ and $p31m$ groups, which share the same rotational symmetries but differ in the orientation of their reflection axes: $m_{0,60,120}$ vs $m_{30,90,150}$. The detection rates for the expected reflections in these groups range from 87\% to 100\%. 
On the other hand, sixfold rotations $C_6$ present in $p6$ and $p6m$ are somewhat more challenging to detect, with detection rates ranging from 63\% to 83\%.

Importantly, the model also successfully identifies symmetry operations in the $p4$ and $p4m$ structures: $C^{\pm}_4$ and $m_{45,135}$ (in addition to the
already encountered $m_{0,90}$), neither of which was included in the training dataset. The detection rates for fourfold rotations reach 90--97\%, while those for the reflection symmetries of the $p4m$ group range from 70\% to 93\%. This demonstrates that the model can generalize beyond the rotational orders and wallpaper groups encountered during training, rather than merely reproducing a predefined set of symmetry operations.

An interesting feature of the results is the increased detection rate of reflection symmetries in structures belonging to the $p6$ group. Although these reflections are formally absent, their detection rates reach 20--27\%. This behavior can be partly attributed to the presence of nearly symmetric structures in the generated dataset. For example, a weak breaking of the reflection symmetries of a $p6m$ structure may formally reduce its symmetry group to $p6$, while leaving pronounced signatures of the original reflection symmetries in its Fourier representation.
Since our approach evaluates individual symmetry operations through a continuous score rather than assigning discrete crystallographic labels, it can remain sensitive to such weakly broken symmetries. 

\begin{figure}[bp]
    \centering
    \includegraphics[width=0.5\textwidth]{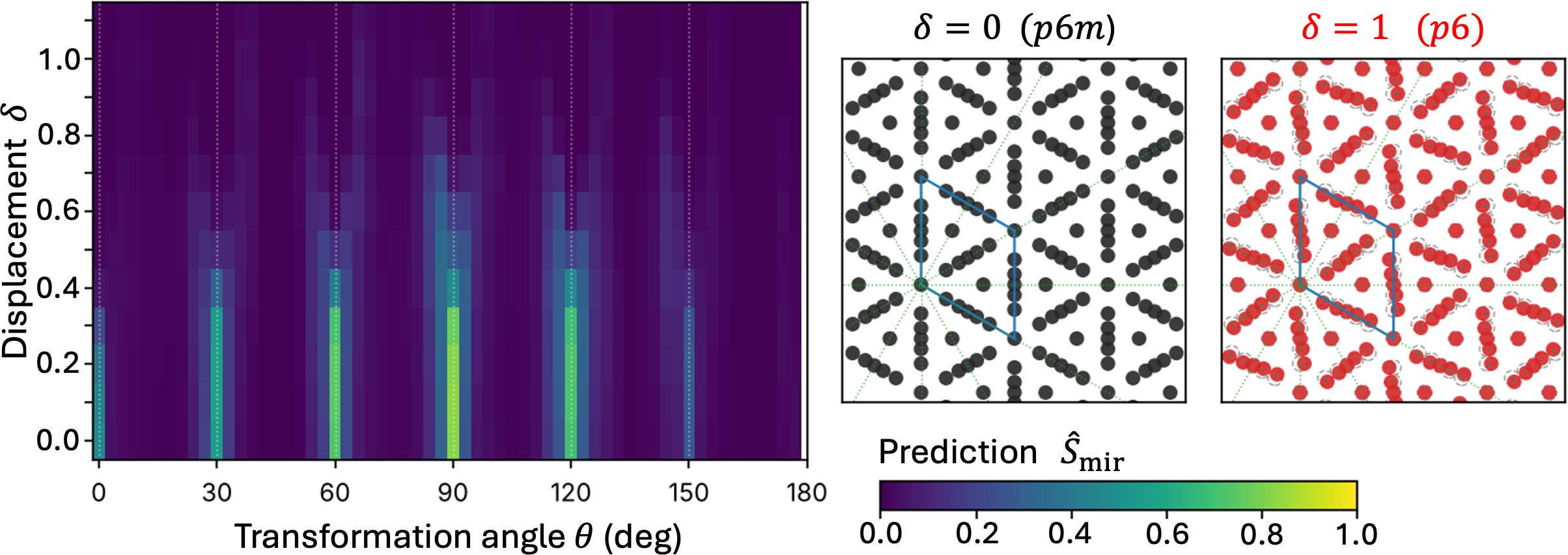}
    \caption{Response of the reflection head to controlled mirror breaking of a $p6m$ structure. Left: predicted score $\hat{S}_\mathrm{mir}$ as a function of the mirror-axis angle $\theta$ (horizontal) and the mirror-breaking displacement $\delta$ (vertical). Right: displacement varying from $\delta=0$ (black $p6m$ structure) to $\delta=1$ (red $p6$ structure).}
    \label{fig:weak}
\end{figure}
To test this interpretation directly, we continuously broke the mirrors of $p6m$ structures by displacing the atoms along a rotationally equivariant field, which preserves the $C_6$ symmetry exactly, and measured the breaking strength $\delta$ as the largest atomic displacement separating the structure from its best-matching mirror image. As shown in Fig.~\ref{fig:weak}, the predicted reflection scores $\hat{S}_\mathrm{mir}$ decrease continuously with $\delta$ and essentially vanish for displacements comparable with the atomic radius, while the $C_6$ rotation scores $\hat{S}_\mathrm{rot}$ remain unaffected, confirming that the network responds to the degree of mirror breaking rather than to the nominal group label.

\section{Generalization to quasicrystals} 
\label{sec:additivity}

The phase-linearity criterion introduced in Sec.~\ref{sec:model} is particularly effective for periodic crystals, where symmetry-induced Fourier phase differences can be represented by linear functions of the physical reciprocal-space coordinates. However, the finite, noisy Fourier spectra generated from our original wallpaper-group dataset did not provide sufficiently reliable additive relations between Bragg peaks for a direct numerical implementation of the more general Fourier-space crystallographic criterion. We therefore constructed a separate synthetic dataset with controlled reciprocal-space geometry and phase relations. Unlike the phase-linearity criterion, additivity is defined on the Fourier module $L$ itself and extends naturally to quasiperiodic structures, whose modules may have rank $D$ greater than the physical-space dimension $d$.

\subsection{Additivity witness}
For a candidate rotation $g_\theta=R_\theta$, we introduce
a unit-modulus representation of the Fourier ratio defined
in Eq.~\eqref{eq:ratio}. Without regularization, $\epsilon=0$,
it can be written as
\begin{equation}
q_\theta(\mathbf{k}) =
\frac{R_{g_\theta}(\mathbf{k})}
{|R_{g_\theta}(\mathbf{k})|}
=
\frac{\rho(R_\theta\mathbf{k})\rho^*(\mathbf{k})}
{|\rho(R_\theta\mathbf{k})||\rho(\mathbf{k})|}.
\label{eq:unit_mudulus_ratio}
\end{equation}
For an exact Fourier-space symmetry, according to Eq.~\eqref{eq:phase_function},
$q_\theta(\mathbf{k}) =
e^{2\pi i\Phi_{R_\theta}(\mathbf{k})}$.
In numerical calculations, a small regularization parameter
$\epsilon$ is added to the denominator to avoid division
by zero.
Rather than probing the linearity of the phase function $\Phi_{R_\theta}(\mathbf k)$
in physical reciprocal space, as in Sec.~\ref{sec:model}, we now
directly probe its additivity on the Fourier module $L$.
Consequently, according to Eq.~\eqref{eq:additivity}, for any three Bragg
vectors satisfying $\mathbf{k}_i+\mathbf{k}_j=\mathbf{k}_l$,
the phase ratios obey
\begin{equation}
q_\theta(\mathbf{k}_l)
q_\theta^*(\mathbf{k}_i)
q_\theta^*(\mathbf{k}_j)=1.\nonumber
\end{equation}
This motivates the weighted phase-closure measure
\begin{equation}
B(\theta)=
\frac{\displaystyle\sum_{(i,j,l)\in\mathcal T}
w_{ijl}\operatorname{Re}\left[
q_\theta(\mathbf k_l)
q_\theta^*(\mathbf k_i)
q_\theta^*(\mathbf k_j)\right]}
{\displaystyle\sum_{(i,j,l)\in\mathcal T}w_{ijl}},
\end{equation}
where \(\mathcal T\) is the set of detected additive triples. The weights $w_{ijl}$ favor high-amplitude Fourier peaks
and penalize deviations from the additive relation
$\mathbf{k}_i+\mathbf{k}_j=\mathbf{k}_l$.

Phase closure alone does not guarantee that the rotated spectrum preserves the Fourier amplitudes. We therefore introduce an amplitude-overlap factor,
\begin{equation}
A(\theta)=1-
\frac{
\sum_i \left(
|\rho(\mathbf{k}_i)|-
|\rho(R_\theta\mathbf{k}_i)|
\right)^2
}{
\sum_i |\rho(\mathbf{k}_i)|^2+
\sum_i |\rho(R_\theta\mathbf{k}_i)|^2+\epsilon
}.
\end{equation}
Here, the summation runs over all detected Bragg peaks
$\mathbf{k}_i$ in the original Fourier spectrum.
The resulting scalar symmetry score combines amplitude agreement and additive phase consistency,
\begin{equation}
S_{\mathrm{add}}(\theta)=
A(\theta)\left[\max(0,B(\theta))\right]^2.
\label{eq:s_add}
\end{equation}
Thus, a high score requires both substantial overlap of Fourier amplitudes and consistency of the symmetry-induced phases with the additive structure of the Fourier module. In contrast to the structure-tensor approach, no linear phase ramp in the two physical reciprocal-space coordinates is assumed.

\subsection{Synthetic data and neural prediction}
\label{sec:quasi_data}

To obtain controlled training spectra, we generated reciprocal-space peak sets from two-dimensional Bravais lattices with rotational orders \(C_2\), \(C_3\), \(C_4\), and \(C_6\). Reciprocal vectors were restricted to complete rotational orbits, and complex amplitudes were assigned consistently within each orbit, including phase factors corresponding to random spatial translations. The spectra were rendered as finite-width Fourier peaks and subsequently enriched with symmetry-covariant satellite clusters, and variations in peak widths and intensities. Additive triples were constructed from the underlying reciprocal-space geometry. Details can be found in Appendix~\ref{app:generation}. 

The NN symmetry detector was trained to predict the additivity score for arbitrary rotation angles, Eq.~\eqref{eq:s_add}. For each Fourier map and angle \(\theta\), the network receives the original and rotated complex spectra, represented by their real and imaginary parts. A shared residual CNN produces a single prediction \(\hat S_{\mathrm{add}}(\theta)\). Training minimizes a weighted mean-squared error against the physically computed score, using randomly sampled angles. Random rotational augmentation further reduces dependence on the absolute orientation of the input.

To test generalization beyond crystallographically allowed rotational orders, we generated two independent families of quasiperiodic spectra, neither included in training. The \(C_{10}\) examples were obtained from five incommensurate plane waves, supplemented by higher harmonics and nonlinear mixing terms. The \(C_{12}\) examples were generated from two triangular wave sets rotated by \(30^\circ\), with interlayer coupling and higher-order contributions. Further details can be found in
Appendix~\ref{app:generation}. In both cases, the Fourier spectra were computed from real-valued spatial densities rather than assembled from prescribed diffraction peaks.

Additive triples $\mathcal{T}$ for these test spectra were identified
directly from the Fourier magnitudes using a KD-tree-based
nearest-neighbor search, without access to the reciprocal
vectors used in their generation. The numerical procedure
is described in Appendix~\ref{app:generation}.

\subsection{Zero-shot generalization and controlled symmetry breaking}

\begin{figure}[tbp]
    \centering
    \includegraphics[width=0.49\textwidth]{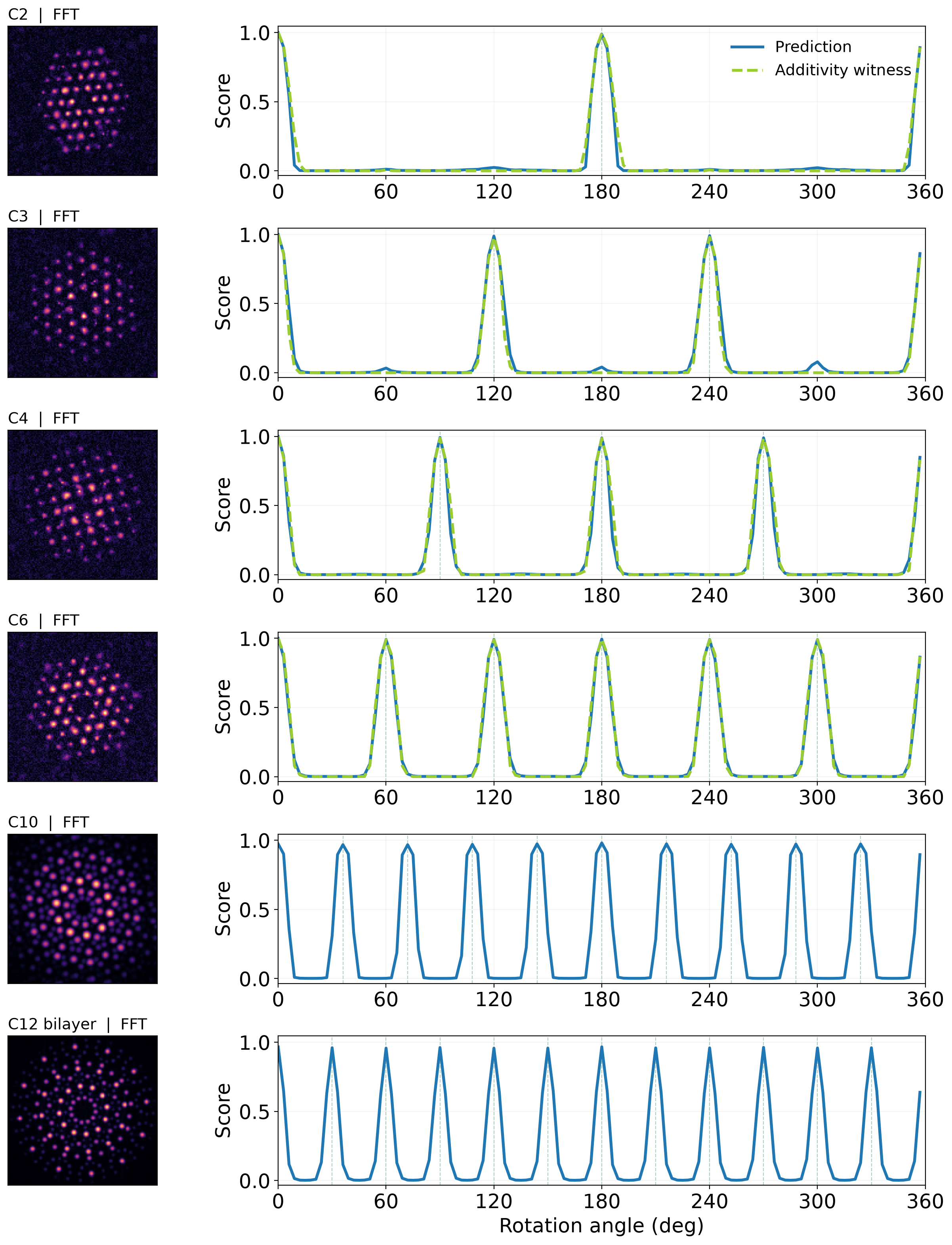}
    \caption{Additivity-based rotational symmetry detection and zero-shot generalization: representative Fourier magnitudes (left) and predicted symmetry-score profiles (right) for \(C_2\), \(C_3\), \(C_4\), \(C_6\), \(C_{10}\), and \(C_{12}\) structures. Solid blue curves denote neural predictions, while dashed green curves show the additivity-based scores for the training rotational orders. The \(C_{10}\) and \(C_{12}\) cases are evaluated zero-shot, without training.}
    \label{fig:add_res}
\end{figure}

Fig.~\ref{fig:add_res} compares the NN predictions with the additivity-based scores for representative periodic structures. For the four rotational orders included in training, $C_{2,3,4,6}$, the predicted profiles closely reproduce the sharp symmetry maxima of the physical score. Importantly, the same network also identifies the characteristic angular sequences of the previously unseen \(C_{10}\) and \(C_{12}\) quasicrystal spectra, with maxima separated by \(36^\circ\) and \(30^\circ\), respectively.
To quantify zero-shot generalization, we evaluated the network on 100 independently generated
$C_{10}$ and 100 $C_{12}$ structures. Using an acceptance threshold $S_{\rm th}=0.5$ and an angular
tolerance of $\pm5^\circ$, all expected rotations were detected in every structure, with no false
positives. These results demonstrate that the pairwise predictor is not restricted to the rotational symmetries represented in the training dataset.

\begin{figure*}
    \centering
    \includegraphics[width=0.99\textwidth]{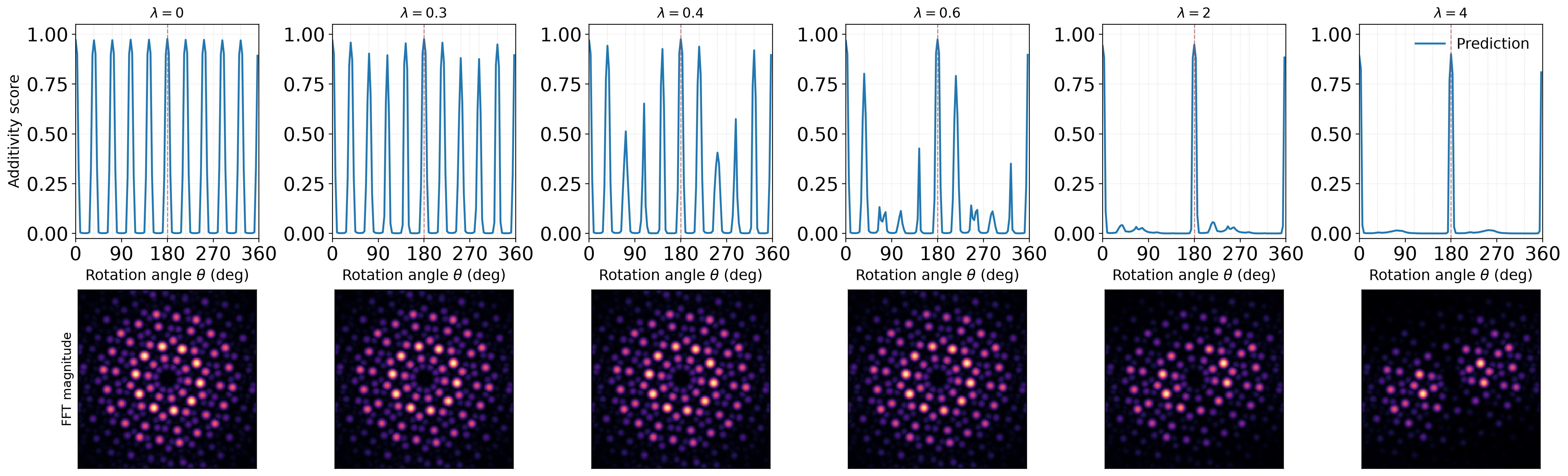}
    \caption{Continuous evolution from tenfold to twofold rotational symmetry under anisotropic Fourier modulation. Top row: predicted symmetry scores \(\hat S_{\mathrm{add}}(\theta)\) for increasing anisotropy strength \(\lambda\). Bottom row: corresponding Fourier magnitudes. The initial tenfold pattern progressively loses its $C_{10}$ peaks, while the inversion-related maxima at \(0^\circ\) and \(180^\circ\) remain dominant.}
    \label{fig:cds}
\end{figure*}
We further investigated the response to controlled symmetry breaking by applying an anisotropic modulation to a \(C_{10}\) Fourier spectrum,
\[
\rho_\lambda(\mathbf k)=
\rho_0(\mathbf k)
\exp\left[
-\lambda
\frac{k_\perp^2}{|\mathbf k|^2+k_c^2}
\right],
\]
where \(k_\perp\) is the component perpendicular to some fixed reciprocal-space direction and \(\lambda\) controls the anisotropy strength. The modulation preserves inversion symmetry while progressively suppressing the higher rotational symmetries of the original spectrum.
As shown in Fig.~\ref{fig:cds}, the predicted symmetry profile evolves continuously from ten approximately equivalent maxima to a predominantly twofold response. Intermediate anisotropies produce unequal peak heights, reflecting partial loss of the original rotational invariance. At sufficiently strong modulation, the maxima at \(0^\circ\) and \(180^\circ\) dominate. This experiment demonstrates that the network responds to changes in the Fourier structure rather than merely assigning a fixed rotational class to each input.

\section{Tests on experimental images}
\label{sec:experimental}

As a first check beyond synthetic data, we perform a one-shot test on
experimental atomic-resolution images, without any retraining of the
network. We use two scanning transmission electron microscopy (STEM) images distributed with the open
AICrystallographer repository~\cite{AICrystallographer}: a monolayer
graphene image from the AtomNet workflow~\cite{Ziatdinov2017ACSNano}
(6~nm field of view, $512\times512$ pixels) and an image of
La-doped BiFeO$_3$ from the FerroNet workflow~\cite{Ziatdinov2019APL}
($2048\times2048$ pixels). The two lattices test different orders:
graphene is expected to show a sixfold axis, the perovskite projection a
fourfold one.

Because the method requires complex Fourier coefficients, we work with
real-space images rather than diffraction intensities. Each image is
mapped onto the input grid of the network as follows. We remove the
slowly varying background with a Gaussian high-pass filter (width of
four lattice periods) and apply a weak low-pass filter matched to the
spectral envelope of the training data. We then resample the image so
that the first Bragg shell, detected from the power spectrum, lies at
$|\mathbf G_1| = 0.9$, the radius typical of the training spectra.
Finally, we multiply by a Gaussian window ($\sigma$ of about two lattice periods) and compute $\rho(\mathbf k)$ with the same
convention as in training. We compare the rotation profile of the
network with the physical witness $S_\mathrm{add}$, Eq.~\ref{eq:s_add}, evaluated
on peaks and additive triples detected in the same spectrum.

\begin{figure}[b]
  \centering
  \includegraphics[width=0.49\textwidth]{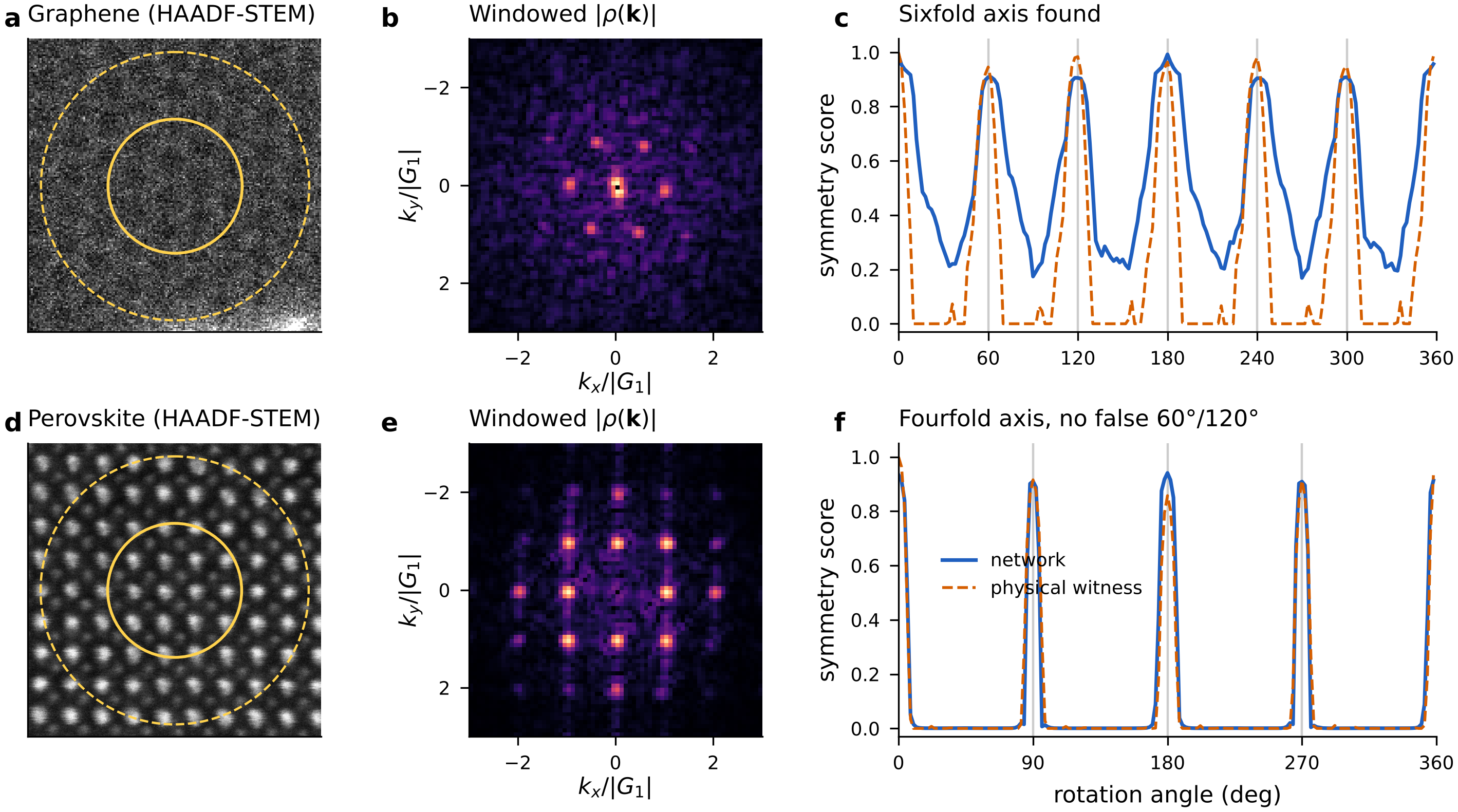}
  \caption{One-shot test on experimental HAADF-STEM images, without retraining. (a)~Monolayer graphene~\cite{Ziatdinov2017ACSNano} and
  (d)~La-doped BiFeO$_3$~\cite{Ziatdinov2019APL}, with the Gaussian analysis window (solid circle: $\sigma$; dashed: $2\sigma$). (b,e)~Modulus of the windowed spectrum after rescaling the first Bragg shell to $|\mathbf G_1| = 0.9$. (c,f)~Rotation profile of the network (solid) and of the physical witness $S_\mathrm{add}$ (dashed); grey lines mark
  the angles expected for a sixfold (c) and a fourfold (f) axis.}
  \label{fig:experimental}
\end{figure}
Fig.~\ref{fig:experimental} shows the result. For graphene
[Fig.~\ref{fig:experimental}(a-c)] the network finds the sixfold axis,
with scores of $0.91$ at $60^\circ$ and $120^\circ$, in agreement with the physical witness ($0.95$ and $0.98$). For the perovskite [Fig.~\ref{fig:experimental}(d-f)] it finds the fourfold axis ($0.91$ at $90^\circ$; physical witness $0.92$) and gives no response at $60^\circ$ or $120^\circ$ ($<0.01$). Scanning the window over the whole images confirms this: the $90^\circ$ score exceeds $0.5$ in $94$--$99\%$ of the 288 perovskite windows, with no false sixfold or threefold response, and the $60^\circ$ score exceeds $0.5$ in $71$--$89\%$ of the 872 graphene windows. The lower graphene fraction reflects the grain boundary, surface contamination and noise present in the image. These tests show that a network trained only on synthetic spectra transfers to experimental images once the scale and window are matched
to training. 

As an experimental test on a quasicrystal, we use TEM of a binary nanocrystal superlattice with dodecagonal quasicrystalline (DDQC) order, published by Ye \emph{et al.}~\cite{Ye2017NatMater}. One of their micrographs shows the DDQC next to a domain of the periodic $\sigma$ phase, a tetragonal approximant whose diffraction pattern is itself pseudo-dodecagonal. Because the two phases are hard to distinguish by diffraction, they provide a stringent test of phase-sensitive symmetry detection. We crop three regions from Fig.~1 of Ref.~\cite{Ye2017NatMater}: one from the DDQC in panel~d and one from each phase in panel~g. We rescale the first Bragg ring to $|\mathbf G_1| = 1.6$ and process the windows as for the crystalline images above
(Fig.~\ref{fig:experimental}).

\begin{figure}[tb]
  \centering
  \includegraphics[width=0.49\textwidth]{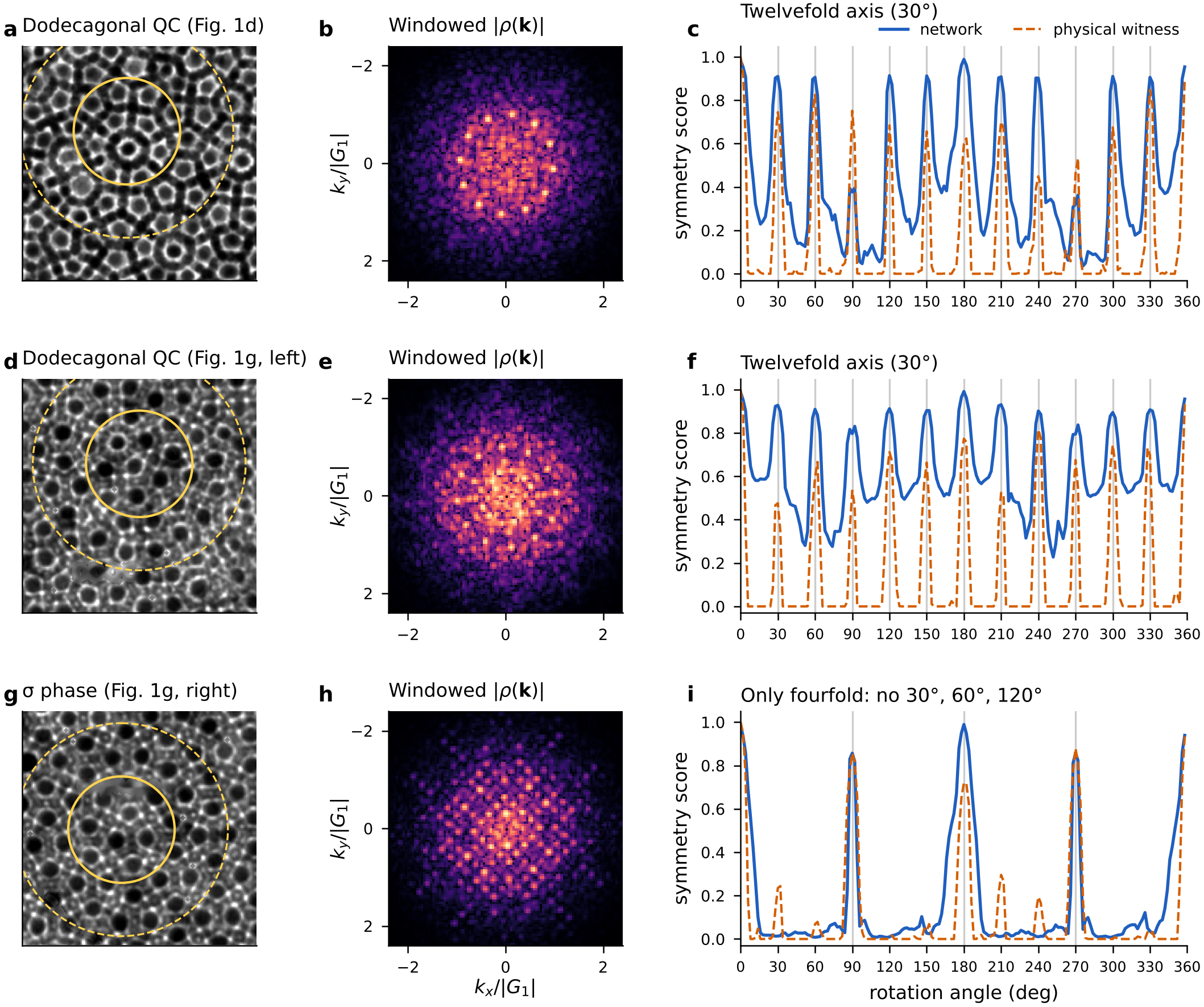}
  \caption{Rotation symmetry of experimental quasicrystalline images. TEM micrographs of a binary nanocrystal superlattice from Ref.~\cite{Ye2017NatMater}:
  (a)~dodecagonal quasicrystal (their Fig.~1d), (d)~dodecagonal quasicrystal and (g)~$\sigma$ phase from the same micrograph (their
  Fig.~1g), with the analysis window (solid circle: $\sigma$; dashed:
  $2\sigma$). (b,e,h)~Modulus of the windowed spectrum. (c,f,i)~Rotation profiles of the network
  (solid) and of the physical witness $S_{\rm add}$ (dashed); grey lines mark the angles of a
  twelvefold (c,f) or fourfold (i) axis.}
  \label{fig:ddqc}
\end{figure}

Fig.~\ref{fig:ddqc} shows one representative window per region. In the DDQC both the network and $S_{\rm add}$ peak at all multiples of $30^\circ$ [Fig.~\ref{fig:ddqc}(c,f)]. In the $\sigma$ phase, recorded in the same micrograph, both find only the fourfold axis [Fig.~\ref{fig:ddqc}(i)]: at $90^\circ$ the network gives $0.86$ and $S_{\rm add}$ $0.86$, whereas at $30^\circ$ and $120^\circ$ the network gives $0.02$.

To supplement the tests, we verified in all experimental examples that replacing the Fourier phases by
random phases while keeping $|\rho(\mathbf k)|$ suppresses $S_{\rm add}$ to $\lesssim 0.1$ at all angles, confirming that the detected symmetry is carried by the phases.

\section{Discussion and Limitations}

The central element of the framework is that symmetry is tested on
Fourier phases rather than on real-space overlap. Because the phase
function $\Phi_g(\mathbf k)$ is defined only up to a gauge, the witnesses never require the
position of a symmetry center, and the same criterion---linearity for
periodic structures, additivity on the Fourier module in general---applies
to crystals and quasicrystals alike. The neural networks trained on these
witnesses evaluate individual operations rather than group labels, which
explains why they detect operations absent from training (the fourfold
axes and $m_{45,135}$ mirrors of $p4$ and $p4m$, and the $C_{10}$ and
$C_{12}$ rotations of quasiperiodic spectra) and why their scores vary
continuously under weak symmetry breaking (Figs.~\ref{fig:weak} and~\ref{fig:cds}).

The experimental tests illustrate the practical consequence of working
with phases. In the nanocrystal superlattice, the dodecagonal
quasicrystal and its $\sigma$-phase approximant produce nearly identical
twelve-peak rings in $|\rho(\mathbf k)|$, yet the phase-based scores
separate a twelvefold from a fourfold axis. The method therefore requires
complex Fourier coefficients, as obtained from real-space images (STEM,
TEM, STM) or, in principle, from phase-retrieval and holographic
techniques, but not from diffraction intensities alone.

Several limitations remain. First, the present study
is restricted to rotations and reflections. Extending
the framework to glide reflections and, more generally,
to affine symmetry operations involving translational
components remains an open question. 
The additivity model so far covers rotations only, but this should be naturally extended by adding a second head.
Second, the present approach identifies individual
symmetry operations independently, without explicitly
enforcing their group compatibility relations.
Incorporating these relations could improve the
consistency of symmetry predictions and enable the
reconstruction of complete symmetry groups.

\section{Conclusions}

We have demonstrated that Fourier-space crystallography provides a physical basis for learning symmetry operations without symmetry labels or prescribed symmetry angles. By exploiting phase linearity and, more generally, phase-function additivity, the proposed framework generalizes beyond the symmetries encountered during training, including tenfold and twelvefold rotational symmetries in quasiperiodic structures. Its continuous response to symmetry breaking further highlights the potential of physics-informed learning for symmetry discovery rather than symmetry classification.
The same phase criterion transfers to experimental electron micrographs
without retraining, recovering the rotation axes of crystalline lattices
and distinguishing a dodecagonal quasicrystal from its
pseudo-dodecagonal $\sigma$-phase approximant, which diffraction alone
hardly separates.

\section*{Acknowledgments}
P.S. was supported in part by the Polish National Science Centre (NCN) Sonata Bis grant 2019/34/E/ST3/00405.
We gratefully acknowledge Polish high-performance computing infrastructure PLGrid (HPC Centers: ACK Cyfronet AGH) for providing computer facilities and support within computational grant no.~PLG/2025/018433. 

\appendix

\section{Gaussian filtering of the phase function}
\label{app:gaussian_filtering}

To improve the model's ability to resolve periodic features in $\mathbf k$-space,
the phase function is processed by a sequence $G_K$ of convolutions
with fixed Gaussian kernels $K$. These kernels are not trained and serve to suppress high-frequency fluctuations, facilitating
the recognition and evaluation of coherent linear patterns.
The same normalized $5\times5$ kernel is used throughout:
\begin{equation}
K=\frac{1}{273}
\begin{pmatrix}
1 & 4  & 7  & 4  & 1\\
4 & 16 & 26 & 16 & 4\\
7 & 26 & 41 & 26 & 7\\
4 & 16 & 26 & 16 & 4\\
1 & 4  & 7  & 4  & 1
\end{pmatrix}.
\label{eq:gaussian_kernel}
\end{equation}
The input is the imaginary component of the bounded
Fourier ratio,
$P_g^{(0)}(\mathbf{k})=
\operatorname{Im}R_g(\mathbf{k})$.
Four consecutive convolutions with unit stride are followed
by one convolution with stride 2 and three further unit-stride
convolutions. All operations use zero padding of two pixels,
preserving the spatial dimensions except at the downsampling
stage. Finally, the central $100\times100$ region on $\mathbf k$-space is extracted
and passed to the structure-tensor analysis.

The filtering pipeline $G_K$ is fixed and differentiable, allowing
gradients from the phase-linearity loss to propagate through
it to the angle-prediction network.

\section{Structure Tensor Score}
\label{app:appstructure_tensor}

\begin{figure}[htbp]
    \centering
    \includegraphics[width=0.49\textwidth]{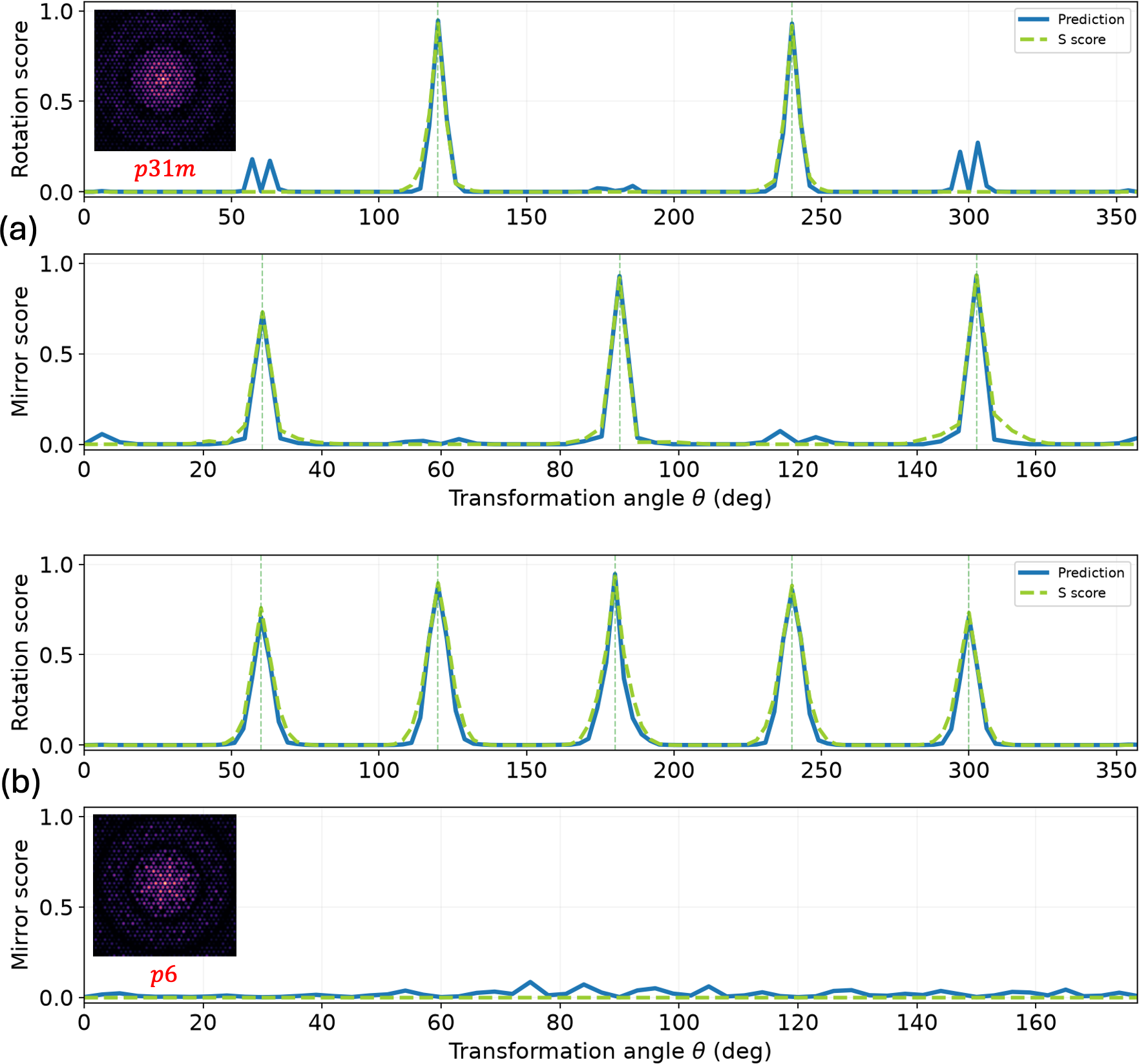}
    \caption{Angular $\theta$ dependence of the structure tensor-based symmetry score $S$ (green dashed lines) and the corresponding neural network predictions (blue solid lines) for representative structures belonging to the (a) $p31m$ and (b) $p6$ wallpaper groups. For each structure, the upper and lower panels show the rotation and reflection scores, respectively. The vertical dotted lines indicate the angles of the actual symmetry operations. Insets show the corresponding Fourier magnitudes.}
    \label{fig:svstheta}
\end{figure}

To illustrate the angular dependence of the structure tensor-based symmetry score $S(\theta)$, we consider two representative structures belonging to the $p31m$ and $p6$ wallpaper groups. As shown in Fig.~\ref{fig:svstheta}, the symmetry operations manifest themselves as distinct peaks in the angular profiles of $S$, allowing their corresponding angles to be accurately identified. For the $p31m$ structure, pronounced peaks appear in both the rotation and reflection scans, whereas for the $p6$ structure, only the rotation scan exhibits distinct symmetry-related peaks. The scores predicted by the NN (blue curve) closely reproduce the physical symmetry profiles, capturing both the positions and the relative heights of the dominant peaks, with minor deviations away from the actual symmetry angles.

\section{Additional examples of the symmetry witness maps}
\begin{figure*}[htbp]
    \centering
    \includegraphics[width=\textwidth]{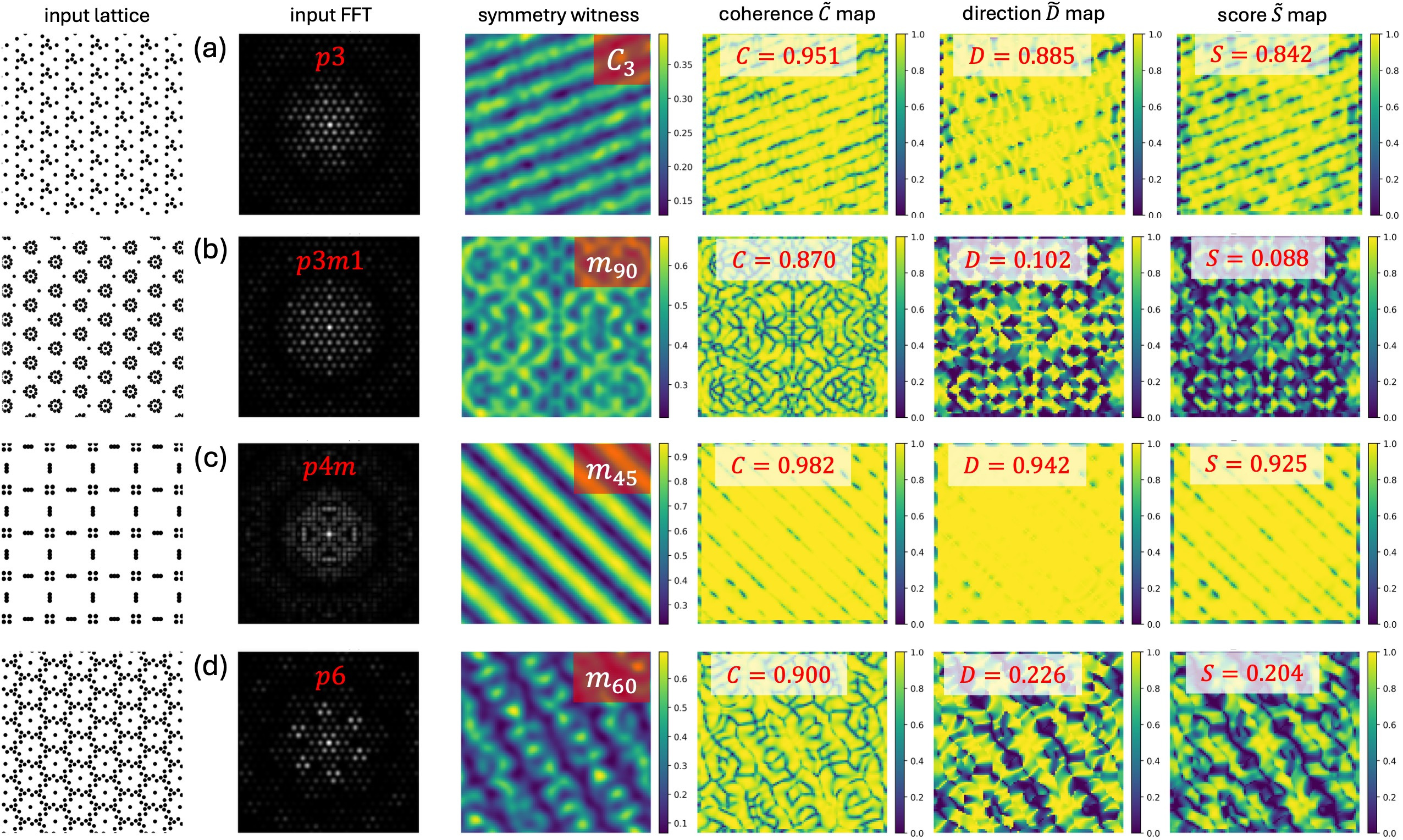}
    
    \caption{Additional examples of symmetry witness $P_g$ and structure tensor maps, analogous to those presented in Fig.~\ref{fig:maps}, for symmetry [(a), (c)] and nonsymmetry [(b), (d)] operations.}
    \label{fig:maps2}
\end{figure*}

To complement the examples presented in Fig.~\ref{fig:maps}  of the main text, Fig.~\ref{fig:maps2} shows additional symmetry witness maps $P_g$ and the corresponding spatial distributions of the structure tensor-based metrics $\tilde{C}$, $\tilde{D}$, and $\tilde{S}$ for different structures and candidate transformations. As in the examples discussed in Sec.~\ref{sec:symmetry_detectors}, transformations corresponding to actual symmetries produce globally aligned stripe patterns, whereas other transformations may exhibit local coherence without global directional consistency. These additional examples illustrate the importance of combining both metrics, $C$ and $D$, into a single symmetry score $S=CD$ to distinguish symmetry from nonsymmetry operations.
\label{app:addmaps}

\section{Generation of synthetic periodic and quasiperiodic Fourier spectra}
\label{app:generation}

Throughout this Appendix, wave vectors are angular wave numbers, i.e.,
$\rho(\mathbf r)=\sum_{\mathbf k}\rho(\mathbf k)\,e^{i\mathbf k\cdot\mathbf r}$,
in contrast to the convention of Eq.~\eqref{eq:fourier_expansion}.

\subsection{Periodic training structures}

The training dataset used in Sec.~\ref{sec:quasi_data} to 
investigate the extension of our method to quasicrystals 
consists of synthetic complex Fourier spectra with rotational 
orders \(n\in\{2,3,4,6\}\). Unlike the quasiperiodic test 
structures described in Sec.~\ref{sec:app_d2}, the training spectra are generated 
directly in reciprocal space, allowing control over the 
positions, amplitudes, and shapes of the Bragg peaks.

For each sample, we construct a two-dimensional reciprocal 
lattice
\begin{equation}
\mathbf k_{pq}=p\mathbf b_1+q\mathbf b_2,
\qquad p,q\in\{-4,\ldots,4\},
\end{equation}
excluding the origin. The reciprocal basis 
\(B=(\mathbf b_1,\mathbf b_2)\) is defined as
\begin{equation}
B=sR(\varphi)B_n,
\end{equation}
where \(R(\varphi)\) is the rotation matrix, 
\(\varphi\sim U(0,2\pi)\) is a uniformly sampled orientation, 
and \(s\sim U(0.75,0.96)\) is a random scale. The reference 
bases for fourfold and threefold/sixfold rotational 
symmetries are
\begin{equation}
B_4=
\begin{pmatrix}
1&0\\
0&1
\end{pmatrix},
\quad
B_{3,6}=
\begin{pmatrix}
1&1/2\\
0&\sqrt{3}/2
\end{pmatrix}.
\end{equation}
For twofold rotational symmetry, we use a generic oblique 
basis
\begin{equation}
B_2=
\begin{pmatrix}
1&\cos\gamma\\
0&\sin\gamma
\end{pmatrix},
\end{equation}
with \(\gamma\sim U(0.75,1.3)\).

The reciprocal-lattice vectors are grouped into rotational 
orbits, each containing \(n\) symmetry-related vectors,
\begin{equation}
\mathcal O(\mathbf k)=
\left\{
R(2\pi j/n)\mathbf k:
j=0,\ldots,n-1
\right\}.
\end{equation}
Only complete orbits satisfying \(|\mathbf k|<4\) are 
retained.
For convenience, the retained reciprocal-lattice 
vectors \(\mathbf k_{pq}\) are reindexed as 
\(\mathbf k_{\mathcal O,j}\), where \(\mathcal O\) 
labels the rotational orbit and \(j=0,\ldots,n-1\) 
labels its members:
\begin{equation}
\mathbf k_{\mathcal O,j}=
R(2\pi j/n)\mathbf k_{\mathcal O,0},
\end{equation}
with \(\mathbf k_{\mathcal O,0}\) denoting an arbitrary 
representative of the orbit.

To preserve the prescribed rotational symmetry, all Bragg peaks belonging
to the same orbit are assigned a common amplitude $a_\mathcal{O}$. In addition, each
spectrum is required to be the Fourier transform of a real density, i.e.,
$\rho(-\mathbf{k})=\rho^{*}(\mathbf{k})$. For $n=2,4,6$ every orbit is closed
under inversion, $\mathbf{k}\to-\mathbf{k}$, and this condition is satisfied
by a real amplitude
\begin{equation}
  a_\mathcal{O}=\xi_\mathcal{O} A_\mathcal{O}\, e^{-\beta|\mathbf{k}_{\mathcal{O},0}|^{2}},
  \label{eq:D7}
\end{equation}
where $\xi_\mathcal{O}\in\{-1,+1\}$ is a random sign and $A_\mathcal{O}\sim U(0.6,1.0)$ is a
random amplitude. For $n=3$ the orbits $\mathcal{O}$ and $-\mathcal{O}$ are distinct; we assign
$a_\mathcal{O}=A_\mathcal{O} e^{i\psi_\mathcal{O}} e^{-\beta|\mathbf{k}_{\mathcal{O},0}|^{2}}$ with
$\psi_\mathcal{O}\sim U(0,2\pi)$ and $a_{-\mathcal{O}}=a_\mathcal{O}^{*}$. Threefold structures are thus
in general non-centrosymmetric, while their Fourier magnitudes, like those
of any real density, are sixfold symmetric. The Gaussian envelope with
$\beta=0.13$ mimics the attenuation of Bragg peak amplitudes at higher
spatial frequencies. To account for an arbitrary choice of the real-space
origin, each Bragg peak is assigned the complex amplitude
\begin{equation}
  \rho(\mathbf{k}_{\mathcal{O},j})=a_\mathcal{O}\, e^{-i\,\mathbf{k}_{\mathcal{O},j}\cdot\mathbf{u}},
  \qquad j=0,\dots,n-1,
  \label{eq:D8}
\end{equation}
where the components of the displacement vector $\mathbf{u}$ are
independently sampled from $U(-1.2,1.2)$.

To obtain realistic peak shapes, each ideal Bragg peak is 
replaced by a cluster of Gaussian components consisting 
of a central peak and four to eight satellites (indexed by $l$). Each 
component is characterized by an offset 
\(\boldsymbol\delta_l\), a relative weight \(c_l\), 
and a width \(\sigma_l\). These parameters are sampled 
independently for each orbit, and the same cluster is 
rotated according to the symmetry-related positions 
of its Bragg peaks.
The resulting complex Fourier spectrum is
\begin{equation}
\begin{split}
F(\mathbf k)={}&
\sum_{\mathcal O}\sum_{j=0}^{n-1}\sum_l
\rho(\mathbf k_{\mathcal O,j})c_l\\
&\times\exp\left[
-\frac{
|\mathbf k-\mathbf k_{\mathcal O,j}
-R(2\pi j/n)\boldsymbol\delta_l|^2
}{2\sigma_l^2}
\right]
+\eta(\mathbf k).
\end{split}
\label{eq:synthetic_spectrum}
\end{equation}
The central component is defined by 
\(\boldsymbol\delta_0=0\). The characteristic scales of 
the satellite offsets \(\boldsymbol\delta_l\) range from 
\(0.07\) to \(0.18\), while the Gaussian widths 
\(\sigma_l\) are sampled from \(U(0.038,0.13)\). 
The relative weights 
are defined as
\begin{equation}
c_l=\frac{\tilde c_l}{\sum_{l'}\tilde c_{l'}},
\end{equation}
where \(\tilde c_l\sim U(0.08,0.5)\) for \(l\geq 1\) 
and \(\tilde c_0=1.5\), ensuring a dominant central 
component.

The final complex spectrum \(F(\mathbf k)\) is evaluated 
on a \(300\times 300\) reciprocal-space grid. Example spectra are shown in Fig.~\ref{fig:add_res}, rows 1-4. 
The additive relations \(\mathbf k_1+\mathbf k_2=\mathbf k_3\) 
used to construct the physics-based symmetry score are 
determined from the underlying reciprocal-lattice vectors 
\(\mathbf k_{\mathcal O,j}\) rather than from the positions 
of the Gaussian satellites 
\(\mathbf k_{\mathcal O,j}
+R(2\pi j/n)\boldsymbol\delta_l\).

\subsection{Tenfold quasiperiodic structures: five-wave generator}
\label{sec:app_d2}

The \(C_{10}\) test structures are constructed from five incommensurate plane waves in real space. Their wave vectors are
\begin{equation}
\mathbf q_j=
q_0
\begin{pmatrix}
\cos(\varphi+2\pi j/5)\\
\sin(\varphi+2\pi j/5)
\end{pmatrix},
\qquad j=0,\ldots,4,
\end{equation}
where \(q_0=1.15\) and \(\varphi\sim U(0,2\pi)\).
The primary field is defined as
\begin{equation}
f(\mathbf{r})=\frac{1}{5}\sum_{j=0}^{4}\cos\!\big[\mathbf{q}_j\cdot(\mathbf{r}-\mathbf{u})\big],
\end{equation}
where the components of the displacement $\mathbf{u}$ are sampled independently from
$U(-2.5,2.5)$; equivalently, $f(\mathbf{r})=\frac{1}{5}\sum_j\cos(\mathbf{q}_j\cdot\mathbf{r}+\phi_j)$
with phases $\phi_j=-\mathbf{q}_j\cdot\mathbf{u}$. Because $\sum_j\mathbf{q}_j=0$, the phase sum
$\sum_j\phi_j$ of the five waves is a gauge invariant that cannot be removed by any translation.
A rotation by $72^\circ$ permutes the waves and is always a symmetry, whereas a rotation by
$36^\circ$ (or $180^\circ$) maps $\phi_j\to-\phi_{j'}$ and is a symmetry only if
$\sum_j\phi_j\equiv 0 \pmod{\pi}$. Our choice gives $\sum_j\phi_j=0$ exactly, so the generated
density has tenfold symmetry. Independently random phases would instead give, in general, only
fivefold symmetry, although the Fourier magnitudes would still be tenfold symmetric, as required by
$|\rho(-\mathbf{k})|=|\rho(\mathbf{k})|$.

To obtain additional diffraction peaks beyond the primary wave vectors, we introduce higher harmonics and nonlinear mixing. The second-harmonic field is
\begin{equation}
h(\mathbf{r})=\frac{1}{5}\sum_{j=0}^{4}\cos\!\big[2\mathbf{q}_j\cdot(\mathbf{r}-\mathbf{u})\big].
\end{equation}
Thus, the complete real-space density is
\begin{equation}
\rho_{10}(\mathbf r)=W(\mathbf r)\big[
f(\mathbf r)+\alpha_2 h(\mathbf r)
+\sum_{s=2}^4\beta_s(f^s-\langle f^s\rangle)\big],
\end{equation}
where \(\langle\,\cdot\,\rangle\) denotes spatial averaging and
$W(\mathbf r)=
\exp\left(-|\mathbf r|^2/(2\sigma_w^2)\right)$
is a Gaussian window. The parameters are
$\sigma_w=19$,
$\alpha_2=0.14$,
$\beta_2=0.95$,
$\beta_3=0.52$,
$\beta_4=0.17$.

The powers \(f^2\), \(f^3\), and \(f^4\) introduce 
additional Fourier components through nonlinear mixing 
of the five primary waves. For example, the quadratic 
term \(f^2\) generates peaks at 
\(\mathbf q_i+\mathbf q_j\) and 
\(\mathbf q_i-\mathbf q_j\), while the higher-order 
terms generate more complex combinations of the 
primary wave vectors. 
In general, before Gaussian windowing, the resulting 
reciprocal vectors can be expressed as
\begin{equation}
\mathbf K=\sum_{j=0}^{4}m_j\mathbf q_j,
\qquad m_j\in\mathbb Z,
\qquad \sum_{j=0}^{4}|m_j|\leq 4.
\end{equation}
This procedure enriches the quasiperiodic Fourier 
spectrum with additional diffraction peaks and 
multiple reciprocal-space shells. Importantly, it 
also introduces additive relations between the peaks, 
which are required to evaluate the phase-additivity 
symmetry score introduced in Sec.~\ref{sec:additivity}.

Using the real-space density, the centered
two-dimensional discrete Fourier transform is then
computed using orthonormal normalization, and the
resulting complex spectrum is normalized by its maximum
modulus. A representative Fourier spectrum of the
five-wave quasiperiodic interference field is shown in
the fifth row of Fig.~\ref{fig:add_res}. The same
structure is used in Fig.~\ref{fig:cds} to investigate
controlled rotational symmetry breaking.

\subsection{Twelvefold quasiperiodic structures: bilayer generator}
\label{sec:app_d3}

The \(C_{12}\) test structures are constructed by 
superposing two triangular wave sets in real space, 
rotated by \(30^\circ\) relative to each other. 
For each layer \(\ell=1,2\), the wave vectors are
\begin{equation}
\mathbf q_{\ell j}=
q_0
\begin{pmatrix}
\cos(\varphi_\ell+j\pi/3)\\
\sin(\varphi_\ell+j\pi/3)
\end{pmatrix},
\qquad j=0,1,2,
\end{equation}
where
\(\varphi_1=\varphi\) and 
\(\varphi_2=\varphi+\pi/6\).
The primary field of each layer is defined as
\begin{equation}
f_\ell(\mathbf{r})=\frac{1}{3}\sum_{j=0}^{2}\cos\!\big[\mathbf{q}_{\ell j}\cdot(\mathbf{r}-\mathbf{u}_\ell)\big],
\end{equation}
where the Cartesian components of the displacement 
vectors \(\mathbf u_\ell\) are independently sampled 
from \(U(-1,1)\).

As in the five-wave generator described in 
Sec.~\ref{sec:app_d2}, additional diffraction peaks 
are introduced through higher harmonics and nonlinear 
mixing. The second-harmonic field of each layer is
\begin{equation}
h_\ell(\mathbf r)=
\frac13\sum_{j=0}^{2}
\cos\left[
2\mathbf q_{\ell j}\cdot
(\mathbf r-\mathbf u_\ell)
\right].
\end{equation}
Defining the total primary field as 
\(f(\mathbf r)=f_1(\mathbf r)+f_2(\mathbf r)\), 
the complete real-space density is
\begin{equation}
\begin{split}
\rho_{12}(\mathbf r)=W(\mathbf r)\big[
&f+\kappa f_1f_2\\
&+\beta_2\sum_{\ell=1}^{2}
(f_\ell^2-\langle f_\ell^2\rangle)\\
&+\beta_3(f^3-\langle f^3\rangle)\\
&+\alpha_2\sum_{\ell=1}^{2}h_\ell
\big],
\end{split}
\end{equation}
where \(\langle\cdot\rangle\) denotes spatial averaging 
and \(W(\mathbf r)\) is the Gaussian window defined 
in Sec.~\ref{sec:app_d2}. The coefficients are
\(\kappa=0.85\), \(\beta_2=0.35\), 
\(\beta_3=0.13\), and \(\alpha_2=0.15\).

The product \(f_1f_2\) introduces additional Fourier 
components through nonlinear mixing of the primary 
waves belonging to different layers, generating peaks 
at \(\mathbf q_{1i}+\mathbf q_{2j}\) and 
\(\mathbf q_{1i}-\mathbf q_{2j}\), with $i,j\in{\{0,1,2\}}$ numbering waves in each layer. Similarly, the 
quadratic terms \(f_\ell^2\) generate combinations of 
wave vectors within each layer, while the cubic term 
\(f^3\) generates higher-order combinations involving 
both layers. As in the \(C_{10}\) generator, this 
procedure enriches the quasiperiodic Fourier spectrum 
and introduces additive relations between diffraction 
peaks.

The centered 
two-dimensional discrete Fourier transform is then 
computed using orthonormal normalization, and the 
resulting complex spectrum is normalized by its 
maximum modulus. A representative Fourier spectrum 
of the bilayer quasiperiodic structure is shown in 
the sixth row of Fig.~\ref{fig:add_res}.

\subsection{Test-set construction and reciprocal-space geometry}
\label{app:triples}

The periodic training samples and quasiperiodic test
samples were generated independently, using different
random seeds. The neural model was trained exclusively
on the rotational orders $C_2$, $C_3$, $C_4$, and $C_6$;
neither $C_{10}$ nor $C_{12}$ was included in training.

For periodic training spectra, the reciprocal vectors
and additive triples were available directly from the
generator. For quasiperiodic test spectra, they were
instead estimated from the generated Fourier images.
Bragg peaks were identified
as local maxima within a $3\times3$ pixel neighborhood,
with amplitudes exceeding $2\%$ of the global maximum.
The detected peaks were ranked by their amplitudes,
and up to 150 peaks were retained.
A $k$-dimensional tree (KD-tree) was constructed from
the coordinates of the detected peaks to efficiently
identify additive relations. For each pair of peaks
$\mathbf{k}_i$ and $\mathbf{k}_j$, a nearest-neighbor
query was performed at $\mathbf{k}_i+\mathbf{k}_j$.
The resulting peak $\mathbf{k}_l$ was accepted if
the geometrical mismatch
\begin{equation}
    \Delta_{ijl} =
    |\mathbf{k}_i+\mathbf{k}_j-\mathbf{k}_l|
\end{equation}
was smaller than a predefined tolerance $\delta_k$.
Each accepted triple was assigned a weight
\begin{equation}
    w_{ijl} =
    \left(
    |\rho(\mathbf{k}_i)|
    |\rho(\mathbf{k}_j)|
    |\rho(\mathbf{k}_l)|
    \right)^{1/3}
    \exp\left(
    -\frac{\Delta_{ijl}^2}{2\delta_k^2}
    \right).
    \label{eq:triples}
\end{equation}
The first factor in Eq.~\eqref{eq:triples} favors high-amplitude Fourier peaks,
whereas the second penalizes deviations from the
additive relation. We used $\delta_k=0.1$ in the
numerical reciprocal-space units and retained up to
120 triples with the highest weights.

This procedure ensures that the reference symmetry
witness for quasiperiodic structures can be evaluated
without prior knowledge of the underlying reciprocal
vectors or generator parameters. Neither peak detection
nor additive-triple construction is required during
neural-network inference.

The resulting test set probes whether the learned
predictor can transfer the reciprocal-space additivity
criterion from periodic rank-two lattices to
quasiperiodic structures with higher-rank Fourier
modules, without retraining or explicit symmetry-order
labels.

\bibliographystyle{apsrev4-2}
\bibliography{main}

\end{document}